\documentclass[conference]{IEEEtran}
\IEEEoverridecommandlockouts

\usepackage{cite}
\usepackage{amsmath,amssymb,amsfonts}
\usepackage{graphicx}
\usepackage{textcomp}
\usepackage{xcolor}
\def\BibTeX{{\rm B\kern-.05em{\sc i\kern-.025em b}\kern-.08em
    T\kern-.1667em\lower.7ex\hbox{E}\kern-.125emX}}

\usepackage{bbm}
\usepackage{numprint}
\npthousandsep{,}
\usepackage{algorithm} %
\usepackage{hyperref}
\usepackage{booktabs}
\usepackage{newtxtext}
\usepackage[noend]{algpseudocode} %
\usepackage{balance}
\usepackage{tabularx}

\usepackage{eso-pic}
\AddToShipoutPictureBG*{%
  \AtPageUpperLeft{%
    \put(\LenToUnit{0.5\paperwidth},\LenToUnit{-0.25in}){%
      \makebox(0,0)[t]{\parbox[t]{0.8\paperwidth}{\centering\footnotesize
        This work has been submitted to the IEEE for possible publication.\\
        Copyright may be transferred without notice, after which this version may no longer be accessible.}}}}}

\makeatletter %
\newcommand{\linelabel}[1]{%
  \begingroup
  \edef\@currentlabel{\theALG@line}%
  \label{#1}%
  \endgroup
}
\makeatother

\algrenewcommand\algorithmicprocedure{\textbf{function}} 

\AtBeginDocument{%
  \newcommand{\solution}{\textsc{Opaque}-Nets} %
  \newcommand{\running}{\textsc{Timmy}} %
  \providecommand\BibTeX{{%
    Bib\TeX}}}

\newcommand{\eat}[1]{}
\newcommand{\mat}[1]{\ensuremath{\mathbf{#1}}}
\newcommand{\num}[1]{\numprint{#1}}

\newcommand{\statPIvsGRBSC}{51.48}

\newcommand{\statPIvsBestCA}{4.14}

\newcommand{\statPIvsBestIS}{7.01}

\newcommand{\statPIvsGRBUC}{2.4}
\newcommand{\statPIvsBestUC}{2.4}

\newcommand{\statPIvsGRBMin}{2.4}
\newcommand{\statPIvsGRBApproxMin}{2.4}
\newcommand{\statPIvsGRBMinDataset}{UC}
\newcommand{\statPIvsGRBMax}{51.48}
\newcommand{\statPIvsGRBApproxMax}{51}
\newcommand{\statPIvsGRBMaxDataset}{SC}

\newcommand{\statPITailvsGRBUC}{2.82}

\newcommand{\statISvsCollectCount}{all 100}
\newcommand{\statISvsCollectAvgImprovementPct}{16.83}
\newcommand{\statCAvsCollectCount}{86}
\newcommand{\statCAvsCollectAvgImprovementPct}{3.68}

\newcommand{\statSCApolloEscape}{116}

\newcommand{\statUCRPGAtThreeHundredOPAQUENetsPct}{4.6}
\newcommand{\statUCFinalRPGOPAQUENetsPct}{1.04}
\newcommand{\statUCRPGAtThreeHundredGRBPct}{48.1}
\newcommand{\statUCFinalRPGGRBPct}{0.55}

\newcommand{\statUCFinalRPGConPaSPct}{0.49}
\newcommand{\statUCGRBFirstIncumbentMin}{181}

\newcommand{\statUCGRBFirstIncumbentMax}{664}

\newcommand{\statUCApolloSolvedCount}{99}

\newcommand{\statTrainHoursOPAQUENetsCA}{4.5}

\newcommand{\statTrainHoursOPAQUENetsUC}{56.3}
\newcommand{\statTrainvsSlowestMax}{1.06}
\newcommand{\statTrainvsSlowestMaxDataset}{UC}

\newcommand{\statTrainvsFastestMax}{3.5}
\newcommand{\statTrainvsFastestMaxDataset}{UC}
\newcommand{\statCollectHours}{4.0}
\newcommand{\statCollectSlots}{96}
\newcommand{\statCollectCoreHours}{300}

\newcommand{\statWarmStartImpactMaxValue}{3.09}
\newcommand{\statWarmStartImpactMaxDataset}{UC}
\newcommand{\statWarmStartImpactAvgOthersValue}{1.69}

\newcommand{\statMaxSpeedupTwoWorkers}{1.6}
\newcommand{\statMaxSpeedupFourWorkers}{2.14}

\newcommand{\statSpeedupBatchAvgMin}{8.95}
\newcommand{\statSpeedupBatchAvgMax}{14.92}

\newcommand{\statProjNetvsOPAQUESC}{1.4}

\newcommand{\statProjNetvsOPAQUEUC}{31.4}

\newcommand{\statProjFwdExactOPAQUENetsUC}{13.9}
\newcommand{\statProjFwdSurrOPAQUENetsUC}{10.0}

\newcommand{\statProjNetTrainDaysUC}{30.6}
\newcommand{\statProjNetTrainSlowdownUC}{13.0}

\newcommand{\statGCPPeakReduction}{5.74}
\newcommand{\statGCPRuntimeCost}{0.37}
\newcommand{\statGCPRuntimeCostPct}{15}
\newcommand{\statAMPPeakReduction}{1.66}
\newcommand{\statAMPSpeedup}{1.32}
\newcommand{\statGCPAMPPeakReduction}{7.0}
\newcommand{\statGCPAMPvsGCPPeakReductionPct}{19}
\newcommand{\statSCBenchBatchSize}{28}
\newcommand{\statSCBenchSteps}{20}

\newcommand{\statCLWindows}{100}
\newcommand{\statCLPairedSeeds}{3}

\newcommand{\statCLPIvsGRBMin}{2.3}
\newcommand{\statCLPIvsGRBMax}{8.8}

\newcommand{\statCLPIvsWarmMin}{1.5}
\newcommand{\statCLPIvsWarmMax}{2.3}
\newcommand{\statCLPILowerShareMin}{89}

\newcommand{\statCLLoopvsGRBSix}{1.67}

\newcommand{\statCLShortFallbacksGRBMax}{74}

\newcommand{\statCLShortFallbacksWarmMax}{36}

\newcommand{\statCLFiveSavingvsGRBLoopMax}{10.7}

\newcommand{\statCLFiveFallbacksGRBMax}{21}

\newcommand{\statCLFiveFallbacksWarmMax}{3}

\newcommand{\statSCCustomInstances}{100}

\newcommand{\statSCCustomFinalRPGCustom}{0.0002}

\newcommand{\statSCCustomPIvsND}{3.3}
\newcommand{\statSCCustomPIWinsvsND}{100}

\newcommand{\statSCCustomFinalRPGApollo}{0.0006}

\newcommand{\statSCCustomFinalWinsvsApollo}{86}

\newcommand{\statAblSeeds}{3}

\newcommand{\statAblShufflePIvsPredMin}{4.2}
\newcommand{\statAblShufflePIvsPredMax}{26}
\newcommand{\statAblShufflePairs}{1,200}

\newcommand{\statAblShuffleWorseThanGRBDatasets}{IS, CA, and UC} %

\begin{document}

\title{\solution{}: \underline{O}ptimizing \underline{P}rescriptive \underline{A}nalytics \underline{Que}ries with Constrained Neural \underline{Net}work\underline{s}}

\author{\IEEEauthorblockN{Martin Moesmann}
\IEEEauthorblockA{\textit{Aalborg University}\\
Aalborg, Denmark \\
mmoes@cs.aau.dk}
\and
\IEEEauthorblockN{Matthias Boehm}
\IEEEauthorblockA{\textit{TU Berlin \& BIFOLD}\\
Berlin, Germany \\
matthias.boehm@tu-berlin.de}
\and
\IEEEauthorblockN{Torben Bach Pedersen}
\IEEEauthorblockA{\textit{Aalborg University}\\
Aalborg, Denmark \\
tbp@cs.aau.dk}}

\thispagestyle{plain}
\pagestyle{plain}

\maketitle

\begin{abstract}
Prescriptive analytics turns data into decisions by solving large and complex constrained optimization problems. Systems for in-database prescriptive analytics compile declarative optimization queries into Mixed-Integer Linear Programs (MILPs), whose solving often dominates query cost.
Yet MILP solvers and recent Machine Learning (ML) heuristics struggle with large-scale problems and low-latency optimization requests.
We introduce \solution{} as a general framework for learned parametric query optimization of Prescriptive Analytics Queries (PAQs). A PAQ is an optimization query template whose instantiations generate a recurring workload of similar MILPs across data inputs and parameters. Our framework encodes MILPs as bipartite graphs and trains a constrained neural network: a graph neural network with a self-supervised loss and a novel polytope projection layer, scaled via incremental, distributed computation. At inference, each prediction yields a plan for an iterative search algorithm that finds close-to-optimal solutions early, with an eventual optimality guarantee.
Compared to state-of-the-art ML heuristics, \solution{} models are easier to train and handle over an order of magnitude more variables and constraints than previously shown, while achieving a $\sim$\statPIvsGRBApproxMin{}\texttimes{} to $\sim$\statPIvsGRBApproxMax{}\texttimes{} smaller optimality gap over time than the Gurobi solver.
\end{abstract}

\section{Introduction}\label{sec:introduction}

\textit{Prescriptive analytics} turns data into decisions by solving constrained optimization problems \cite{CohenDDHW09,Haas2011DataDead,lustig2010analytics,frazzetto2019prescriptive} in domains from energy to finance and healthcare \cite{goyal2016asset,ravi2021optimizing,shi2023operations,oudani2023prescriptive,karakaya2024sensor,ceselli2019optimized}. In-database prescriptive analytics  made a case for declarative interfaces and system optimizations \cite{Meliou2025DataManagement}. Systems such as SolveDB+ \cite{10.1145/2949689.2949693,637c08fe03b74483827708ed0c8d6fe5} and package query engines \cite{10.14778/2904483.2904489,10.1007/s00778-017-0483-4,10.1145/3093754.3093761} compile declarative optimization queries over relational data into \textit{Mixed-Integer Linear Programs (MILPs)} and evaluate them with solvers such as Gurobi \cite{gurobi} or CPLEX \cite{cplex2009v12}. The solver often dominates query cost: MILP solving is NP-hard, with runtime and memory growing steeply and unpredictably with problem size.

\textbf{Prescriptive Analytics Queries (PAQs):} Such optimization queries are rarely evaluated only once. We define a \emph{PAQ} as a \textit{declarative optimization query template} (e.g., a SolveDB+ or package query), parameterized by data inputs and tuning knobs. Each parameter binding instantiates a MILP, and bindings recur as new data arrives and users explore what-if scenarios, yielding a \emph{recurring workload} of similar instances. 

\textbf{Example 1 (Energy Unit Commitment Problem):} 
Unit Commitment (UC) \cite{padhy2004unit} schedules dispatchable power plants to cover demand unmet by renewables at minimum cost, subject to minimum up/down times, ramp limits, reserves, etc. The grid and its generator fleet are treated as fixed, while forecasts, current generator states, and what-if assumptions parameterize the PAQ template. Operationally, UC problems are re-instantiated in sliding (e.g., hourly) planning windows---and far more often for ad-hoc scenarios---under strict market deadlines, often with over $\mathcal{O}(10^5)$ variables and constraints. Beyond a warm start from a past instance (rejected if infeasible), an off-the-shelf solver evaluates each MILP in isolation.

\textbf{PAQs and Parametric Query Optimization:} This example fits into the setting of \textit{Parametric Query Optimization (PQO)} \cite{ioannidis1992parametric}. Learned PQO \cite{vaidya2022leveraging,doshi2023kepler,mo2024rankpqo} and learned query optimizers as such \cite{marcus2019neo,yang2022balsa,zhu2023lero} show that workload-tailored models can outperform workload-agnostic optimizers. In this paper, we apply learned PQO to PAQs. We use a \textit{constrained neural network} \cite{kotary2021end,dontidc3}, i.e., a \textit{Graph Neural Network (GNN)} whose outputs are made to satisfy each instance's constraints. Trained offline on PAQ instances, it gives each new binding a plan for the solver, a sequence of smaller subproblems centered on a predicted solution. As with relational plans, following this plan only affects efficiency, not correctness (optimality).

\textbf{Limitations of Existing Work:} Machine Learning (ML) heuristics for MILP \cite{bengio2021machine,nair2020solving,han2023gnn,huang2024contrastive,liu2025apollo,geng2025differentiable} are candidates for learned PAQ optimization, but none addresses all three \textit{challenges} below:

\emph{(C1) Label Dependence:} Existing methods are predominantly supervised and learn from pools of solutions to solved instances \cite{nair2020solving,han2023gnn,huang2024contrastive,liu2025apollo}. On harder instances, these solutions are only approximate, and with many equally good alternatives, a subsample of them is an ill-posed learning target. %

\emph{(C2) Correctness:} Existing methods prune the search space by fixing variables or restricting the solver to a fixed radius around a predicted center \cite{nair2020solving,han2023gnn,huang2024contrastive,liu2025apollo,geng2025differentiable}, which can cut off the optimum or leave no feasible solution. 

\emph{(C3) Scalability:} Existing methods have only shown substantial gains on a few thousand variables and constraints. At larger scale, their predictions must still be reconciled with the constraints, which they only \textit{encourage}, implicitly by imitating feasible solutions \cite{nair2020solving,han2023gnn,huang2024contrastive,liu2025apollo} or via soft penalty terms \cite{geng2025differentiable}. \textit{Guaranteeing} even linearly feasible model outputs instead means projecting each output onto a problem-specific polytope, i.e., solving one large quadratic program per instance and epoch, or hundreds of thousands per training run.

\textbf{Contributions:} To address these challenges, we introduce \solution{}. ``\textsc{Opaque}'' alludes to the difficulty of combinatorial search space reasoning. Our technical contributions are:
\begin{itemize}
\item \textbf{\solution{} Framework} (Section~\ref{sec:technical-contribution}): A scalable \textit{polytope projection layer}, a label-free \textit{self-supervised loss function} whose minimizers are \textit{exactly} the optimal MILP solutions, and an \textit{iterative search algorithm}: good predictions pay off early, and eventual optimality is guaranteed.
\item \textbf{Scalable Polytope Projection} (Section~\ref{sec:performance}): Heterogeneous batching, cross-epoch warm starts, affinity-based distributed solving with unbiased sampling, and warm-started, exact gradient computation.
\item \textbf{Experiments} (Section~\ref{sec:experiments}): On four PAQ workloads, including European-scale UC instances over an order of magnitude larger than previously demonstrated for ML baselines, \solution{} achieves a $\sim$\statPIvsGRBApproxMin\texttimes{} to $\sim$\statPIvsGRBApproxMax\texttimes{} smaller optimality gap over time than Gurobi.
\end{itemize}

\section{Preliminaries}\label{sec:preliminaries}

\subsection{Mixed-Integer Linear Programming}\label{sec:milp}

\textbf{Problem Formulation:} We consider MILPs of the form:
\begin{equation}\label{eq:milp}
    \begin{aligned}
    \underset{\mat{x} \in [0, 1]^n}{\text{minimize}} \quad & \mat{c}^\top \mat{x} \\
    \text{subject to} \quad & \mat{A} \mat{x} \leq \mat{b} \quad\wedge\quad x_i \in \mathbb{Z} \quad \forall i \in \mathcal{I}
    \end{aligned}
\end{equation}
where $\mat{A} \in \mathbb{R}^{m \times n}$, $\mat{b} \in \mathbb{R}^m$, $\mat{c} \in \mathbb{R}^n$, and $\mathcal{I} \subseteq \{1, \ldots, n\}$ are the indices of integral variables. A PAQ, modeled as a \textit{parametric program}, is instantiated by $\mat{A}$, $\mat{b}$, $\mat{c}$, and $\mathcal{I}$, with possibly \textit{heterogeneous} values of $m$ and $n$ across instances. The set of inequalities $\mat{A} \mat{x} \leq \mat{b}$ alongside \textit{unit-box} constraints $\mat{x} \in [0, 1]^n$ defines a \emph{convex polytope} $\mathcal{P}$. Without loss of generality, we only cover inequality constraints and minimization problems \cite{kochenderfer2019algorithms}, and restrict ourselves to $\mat{x} \in [0, 1]^n$, simplifying numeric scaling, handling of variable discreteness, and more \cite{han2023gnn,tang2024learning}. In \solution{}, affine rescaling maps bounded continuous variables into this range, and, for embedding, each constraint and $\mat{c}$ are $\ell_1$-normalized, yielding a solution-equivalent model.
By convention, $\mat{x}$ and $\boldsymbol{\lambda}$ denote \textit{locally-scoped optimization variables}, reused across formulations.

\textbf{Example 2 (\running{}, the Running Example):}
     To illustrate concepts, we use a toy MILP as a running example, named \running{}, after a vague visual resemblance to $\mat{A}$'s non-zeros $(\mathcal{T}\sim7, \textit{I}\sim1, \mathcal{M}\sim-3, \mathcal{M}\sim-3, \mathcal{Y}\sim4)$, defined by: 
    \begin{equation}\label{eq:timmy}
        \begin{aligned}
            \mat{A} = 
            \begin{bmatrix}
            7 & 1 \\
            -3 & -3 \\
            0 & 4
            \end{bmatrix}, \quad
            \mat{b} = 
            \begin{bmatrix}
            2.25 \\
            2.7 \\
            0.9
            \end{bmatrix}, \quad
            \mat{c} = 
            \begin{bmatrix}
            0 \\
            1\\
            \end{bmatrix}, \quad
            \mathcal{I} = \{1\}
        \end{aligned}
    \end{equation}
    \running{}'s solution is simply $\mat{x}^* = [0, 0]$ with objective value 0.

\begin{figure}[!t]
  \centering
  \begin{minipage}[c]{0.38\linewidth}
    \centering
    \includegraphics[width=\linewidth]{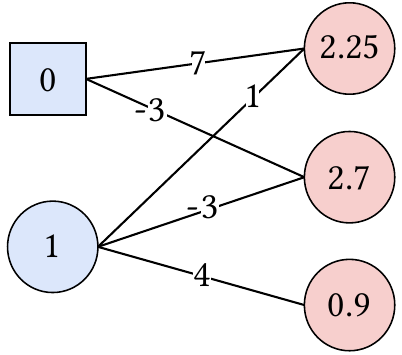}
  \end{minipage}\hfill
  \begin{minipage}[c]{0.56\linewidth}
    \centering
    \includegraphics[width=\linewidth]{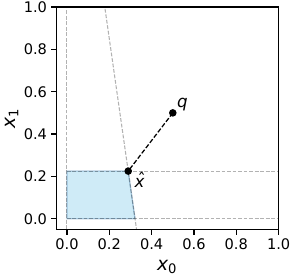}
  \end{minipage}
  \caption{\running{}. Left: As a bipartite graph, where variable nodes (blue, square = binary) encode $\mat{c}$, constraint nodes (red) encode $\mat{b}$, and edges encode $\mat{A}$'s non-zeros. Right: Projecting $\mat{q} = (0.5, 0.5)$ onto \running{}'s polytope, bounded by the $[0, 1]^2$ box and \running{}'s inequalities (grey dashed lines).}\label{fig:timmy}
\end{figure}

\textbf{MILPs as Graphs:} MILPs as in Eq.~\eqref{eq:milp} are encoded as \emph{bipartite graphs} for input to GNNs \cite{gasse2019exact,han2023gnn,nair2020solving}. Specifically, let $\mathcal{G} = (\mathcal{V}, \mathcal{C}, \mathcal{E})$ denote a bipartite graph with $|\mathcal{V}| = n$ variable nodes and $|\mathcal{C}| = m$ constraint nodes, and an undirected edge $e_{i,j} \in \mathcal{E}$ iff $\mat{A}_{i, j} \neq 0$. For ML purposes, each node and edge can be embedded into feature vectors, e.g., including the coefficients of $\mat{b}$ and $\mat{c}$ in corresponding constraint and variable node embeddings, and $\mat{A}$'s non-zeros in corresponding edge embeddings. Figure~\ref{fig:timmy} (left) shows \running{}'s encoding.

\subsection{Message-Passing Graph Neural Networks}

The predominant type of GNN is the \emph{message-passing neural network} (MPNN) \cite{wu2020comprehensive}, which we simply refer to as a ``GNN''. Within an MPNN layer, the next hidden representation of a node's feature embedding vector $\mat{h}_i^{\prime}$ is given by:
\begin{equation}\label{eq:mpnn}
    \begin{aligned}
        \mat{h}^{\prime}_i = \gamma_{\theta} \left(\mat{h}_i,
        \bigoplus_{j \in \mathcal{N}(i)} \, \phi_{\theta}
        \left(\mat{h}_i, \mat{h}_j,\mat{e}_{j,i}\right) \right)
    \end{aligned}
\end{equation}
where $\mathcal{N}(i)$ are the indices of node $i$'s neighbors, $\mat{e}_{j,i}$ embeds edge features between $i$ and $j$, $\bigoplus$ denotes a differentiable, \emph{permutation-invariant} function (e.g., + or $\cdot$), and $\gamma_{\theta}$ and $\phi_{\theta}$ are differentiable functions, e.g., multilayer perceptrons.

\textbf{Advantages:} MPNNs handle MILPs with \emph{heterogeneous dimensions} without padding or variable/constraint ordering, and naturally leverage the sparsity of MILP models, often with 98\%+ zeroes in $\mat{A}$ (i.e., the number of non-zeros $\text{nnz}(\mat{A}) \ll m \cdot n$), for higher \emph{scalability}: the number of messages per layer is \emph{linear} in the number of edges, $\mathcal{O}(|\mathcal{E}|)$ \cite{wu2020comprehensive}.

\begin{figure*}[ht]
  \centering
  \includegraphics[width=0.68\linewidth]{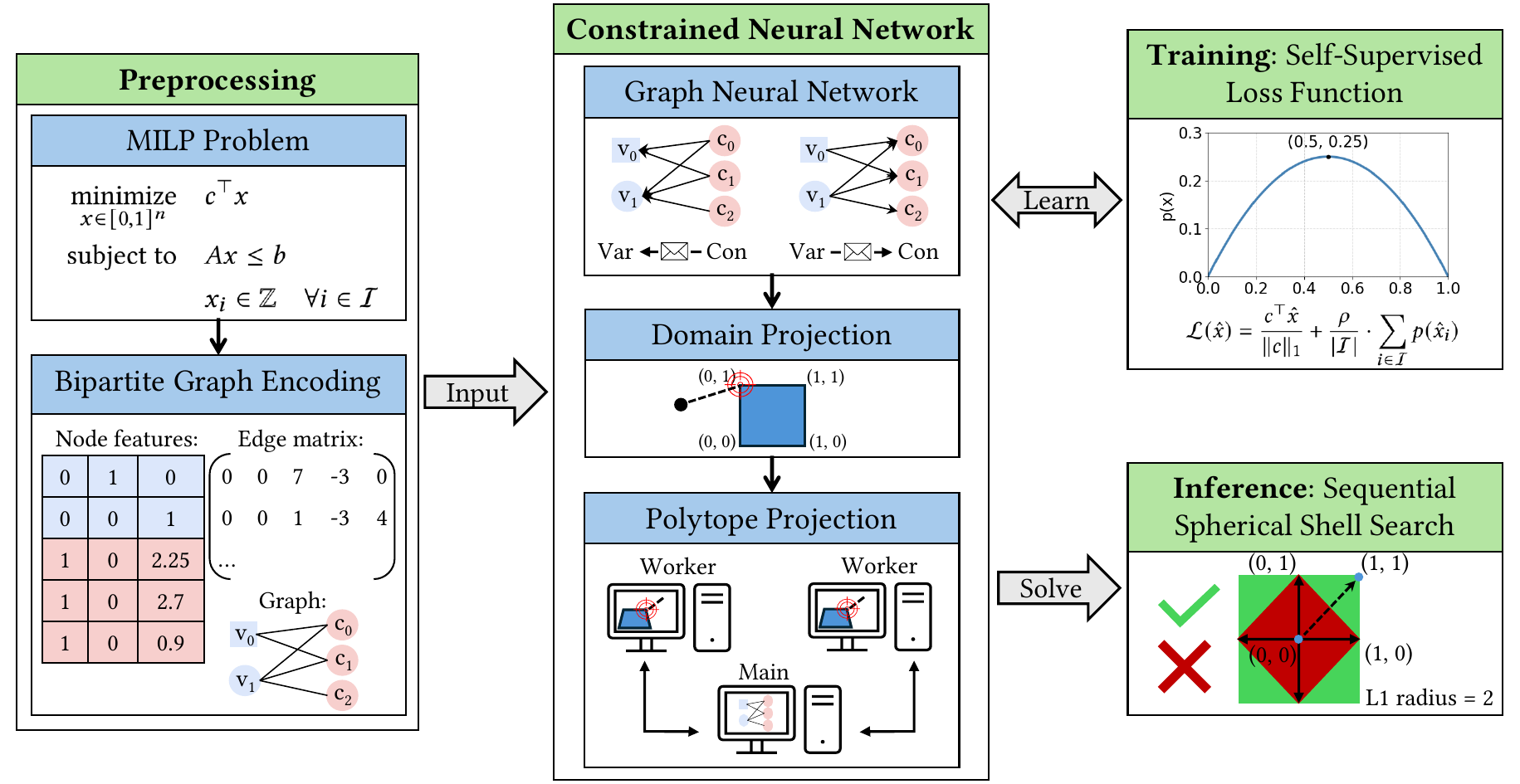}
  \caption{Overview of the \solution{} Framework.}\label{fig:framework}
\end{figure*}
\subsection{Differentiable Optimization Layers}
\label{sec:diferentiable-optimization-layers}

\textit{Differentiable Optimization Layers (DOLs)} are useful for introducing constraints in neural networks. Our \textit{polytope projection layer}, a DOL, keeps all network outputs in $\mathcal{P}$, up to solver tolerance, during training and inference, made efficient by incremental, distributed computation (see Section \ref{sec:performance}).

\textbf{Forward Pass:} DOLs solve optimization problems parameterized by layer inputs and/or learnable weights. We treat these inputs as one (concatenated) input $\mat{z} \in \mathbb{R}^k$. The layer's output per batch element is the solution $\mat{x}^* \in \mathbb{R}^{\tilde{n}}$ of:
\begin{equation}\label{eq:diffopt-forward}
    \begin{aligned}
    \underset{\mat{x}}{\text{minimize}} \quad & f(\mat{x}, \mat{z}) \text{ subject to } g(\mat{x}, \mat{z}) \leq \mat{0} \\
    \end{aligned}
\end{equation}
where $g : \mathbb{R}^{\tilde{n}} \times \mathbb{R}^k \mapsto \mathbb{R}^{\tilde{m}}$ defines the left-hand sides of the inequality constraints. The layer's gradient is obtained on the backward pass by \emph{explicit} or \emph{implicit} differentiation. The explicit strategy \emph{unrolls} steps of iterative forward-pass optimization via \emph{automatic differentiation}, like PyTorch's \emph{autograd} \cite{dontidc3,andrychowicz2016learning}. While simple, it causes large computational graphs and resource usage for many iterations \cite{geng2021training}.

\textbf{Implicit Backward Pass:} To remedy such issues, an implicit strategy instead finds the gradient of solving the problem in Eq.~\eqref{eq:diffopt-forward} by \emph{solving a linear system} w.r.t. its optimality conditions \cite{geng2021training,amos2017optnet}. If the problem in Eq.~\eqref{eq:diffopt-forward} is \emph{convex}, the \emph{Karush-Kuhn-Tucker (KKT) conditions} \cite{karush1939minima,kuhn2013nonlinear} suffice to certify global optimality for a \emph{primal-dual solution pair} $\mat{s}^* = [\mat{x}^*, \boldsymbol{\lambda}^*]$. Their equality conditions, stationarity and complementary slackness, form a \emph{root-finding problem} $F(\mat{s}^*, \mat{z}) = \mat{0}$ \cite{kolter2020deepimplicit}. Since we only need local derivatives, and complementarity implies zero-gradients for $g(\mat{x}^*, \mat{z})$ or $\boldsymbol{\lambda}^*$ at the solution, we can ignore the inequality conditions \cite{geng2025differentiable,amos2017optnet}.

\textbf{Implicit Function Theorem:} The \emph{Implicit Function Theorem (IFT)} \cite{krantz2002implicit} then reinterprets $\mat{s}^*$ as a function of the layer's inputs and weights $\mat{z}$ \cite{kolter2020deepimplicit}: if $F$ is continuously differentiable with a non-singular Jacobian $\frac{\partial F}{\partial s}$ at a root $(\mat{s}_0, \mat{z}_0)$, near $\mat{z}_0$, there is a unique, continuously differentiable solution mapping $\mat{s}^*(\mat{z})$ with $F(\mat{s}^*(\mat{z}), \mat{z}) = \mat{0}$. The chain rule gives its Jacobian and, for training, the total derivative of the loss $\mathcal{L}(\mat{x}^*(\mat{z}))$ \cite{kolter2020deepimplicit}:
\begin{equation}\label{eq:root-finding-post}
        \frac{\partial s^*}{\partial z} = -\left(\frac{\partial F}{\partial s}\right)^{-1}\frac{\partial F}{\partial z}
        \Rightarrow
        \frac{d \mathcal{L}}{dz} = - \frac{\partial \mathcal{L}}{\partial s^*} \left( \frac{\partial F}{\partial s} \right)^{-1} \frac{\partial F}{\partial z}
\end{equation}
where $\frac{\partial \mathcal{L}}{\partial s^*} = [\frac{\partial \mathcal{L}}{\partial x^*}, \mat{0}]$, since the loss depends only on $\mat{x}^*$. Hence, we solve a single (adjoint) linear system instead of inverting the large KKT-condition matrix $\frac{\partial F}{\partial s}$ \cite{amos2017optnet,butler2023efficient}.

\section{The \solution{} Framework}\label{sec:technical-contribution}

Figure~\ref{fig:framework} provides an overview of the \solution{} framework. MILP problems are encoded as graphs and embedded as tensors (Section \ref{sec:milp}), which are passed through our \textit{constrained neural network}: a GNN backbone, followed by \textit{two projections} in sequence, pushing variable logits into the \textit{integer-feasible unit box}, and then projecting this output onto each input problem's \textit{polytope $\mathcal{P}$} by distributed, incremental computation. All operations are \textit{end-to-end-differentiable} during training, with polytope constraints enforced as \textit{hard} constraints by the polytope projection layer, and integrality as a \textit{soft} constraint by an adaptive regularizer in a \textit{self-supervised loss function}. During inference, we accelerate an exact solver by using network outputs as centers for \textit{iterative search} in expanding shells, guaranteeing eventual optimality.

\subsection{Graph Neural Network}
\label{sec:gnn-arch}
We use the well-established \emph{half-convolution} architecture for bipartite MILP graphs \cite{gasse2019exact, han2023gnn}. Recently proposed alternative MILP problem representations and backbones, with different pros and cons versus GNNs \cite{wang2026milpnet,huang2026general}, are also compatible with the rest of our framework.

\subsection{Domain Projection}\label{sec:differentiable-sampling}
Eq.~\eqref{eq:milp} bounds variables to the unit box, $\mat{x} \in [0, 1]^n$, and integer domain, according to $\mathcal{I}$. It is simple to make logits satisfy these per-variable \textit{domain constraints} by hard clamping and rounding. While exact, this projection has zero or undefined gradients everywhere. Instead, we use a differentiable surrogate on the GNN's variable-node logits $\mat{u} \in \mathbb{R}^n$: 
\begin{equation}\label{eq:binary-concrete-logistic-normal}
    \begin{aligned}
    q_i = 
        \begin{cases}
               \text{sigmoid}\left( \frac{u_i + \epsilon}{T} \right),\; \epsilon \sim \text{Logistic}(0, 1) & \text{if } i \in \mathcal{I}\\
                \text{sigmoid}\left( u_i \right) & \text{if } i \notin \mathcal{I}
        \end{cases}
    \end{aligned}
\end{equation}
where by default, we use the recommended temperature $T = \frac{2}{3}$ \cite{maddison2017concrete}. The sigmoid function thus replaces clamping, while \textit{Binary Concrete distribution} sampling, approximating \emph{Bernoulli distribution} sampling as $T  \rightarrow 0$, replaces rounding.

\subsection{Polytope Projection}
\label{sec:polytope-constraint-handling-layer}

\textbf{Projection Problem:} On the forward pass, the following \emph{quadratic programming problem} is solved, projecting $\mat{q} \in (0, 1)^n$ from the domain projection layer onto the polytope $\mathcal{P}$ of each MILP instance, obtaining projected point $\hat{\mat{x}}$:
\begin{equation}\label{eq:qp}
    \begin{aligned}
    \underset{\mat{x} \in [0, 1]^n}{\text{minimize}} \quad & \frac{1}{2}\|\mat{x} - \mat{q}\|^2_{\mat{W}}
    \quad \text{s.t.} & \mat{A} \mat{x} \leq \mat{b}
    \end{aligned}
\end{equation}
where $\|\mat{y}\|^2_{\mat{W}} = \mat{y}^\top \mat{W} \mat{y}$ for a fixed diagonal $\mat{W} \succ 0$. $\mat{W} = \mat{I}$, our default, gives the Euclidean projection. Larger weights on integer variables (e.g., $w_j = \omega$ for $j \in \mathcal{I}$, else $1$) also project onto $\mathcal{P}$, but by mainly moving continuous variables, stabilizing upstream integer assignments.
For $\mat{W} = \mathrm{diag}(\mat{w}) \neq \mat{I}$, as $\|\mat{x}-\mat{q}\|^2_{\mat{W}} = \|\mat{W}^{1/2}\mat{x} - \mat{W}^{1/2}\mat{q}\|^2_2$, we solve a Euclidean projection of $\mat{W}^{1/2}\mat{q}$ in rescaled variables $\mat{x}' = \mat{W}^{1/2}\mat{x}$ s.t. $\mat{x}' \in [\mat{0}, \sqrt{\mat{w}}]$, $\mat{A}\mat{W}^{-1/2}\mat{x}' \leq \mat{b}$, and map its solution back via $\hat{\mat{x}} = \mat{W}^{-1/2}\hat{\mat{x}}'$. Sandwiched between two constant rescalings, the backward pass derived below applies unchanged to the Euclidean step. Figure~\ref{fig:timmy} (right) shows the Euclidean projection of point $(0.5, 0.5)$ onto \running{}'s polytope.

\textbf{Backward Pass:} Let $\mat{W} = \mat{I}$ for simplicity. On the backward pass, we use the IFT (see Section \ref{sec:diferentiable-optimization-layers}) to formulate the output $\hat{\mat{x}}$ as a function of the input $\mat{q}$. As Eq.~\eqref{eq:qp} is \emph{(strongly) convex}, the KKT conditions (see Section \ref{sec:diferentiable-optimization-layers}) certify optimality: primal/dual feasibility, $\bar{\mat{A}} \hat{\mat{x}} \leq \bar{\mat{b}}$ and $\boldsymbol{\lambda}^* \geq \mat{0}$, as well as stationarity and complementary slackness:
\begin{equation}\label{eq:kkt}
    \hat{\mat{x}} - \mat{q} + \bar{\mat{A}}^{\top}\boldsymbol{\lambda}^* = \mat{0}, \qquad
    \boldsymbol{\lambda}^* \circ (\bar{\mat{A}} \hat{\mat{x}} - \bar{\mat{b}}) = \mat{0}
\end{equation}
where $\circ$ denotes element-wise multiplication, and $\bar{\mat{A}}^\top = [\mat{A}^\top, -\mat{I}_n, \mat{I}_n]$ and $\bar{\mat{b}}^\top = [\mat{b}^\top, \textbf{0}_n^\top, \textbf{1}_n^\top]$ add the unit-box constraints, with identity matrix $\mat{I}_n$ and 0s/1s vectors $\textbf{0}_n$/$\textbf{1}_n$.

\textbf{Active-Set Reduction:} Since local perturbations of $\mat{q}$ only affect dual variables tied to constraints that are ``tight'' or \emph{active} (i.e., where $(\bar{\mat{A}} \hat{\mat{x}})_i = \bar{b}_i)$, with other dual variables being locally zero due to complementarity, we can eliminate all inactive inequality constraints and treat the rest as equalities. Let the \emph{active set} be $\mathcal{A} = \{i : (\bar{\mat{A}} \hat{x})_i = \bar{b}_i\}$, $\mat{A_{act}} = \bar{\mat{A}}_{i \in \mathcal{A}}$, and $\mat{b_{act}} = \bar{\mat{b}}_{i \in \mathcal{A}}$. Replacing complementary slackness in Eq.~\eqref{eq:kkt} with the primal feasibility KKT condition for equality constraints $\mat{A_{act}x} - \mat{b_{act}} = \mat{0}$, we recast Eq.~\eqref{eq:qp} as a root-finding problem $G(\mat{\hat{x}}, \boldsymbol{\lambda}^*, \mat{q}) = \mat{0}$, where:
\begin{equation}\label{eq:root-finding-active}
    \begin{aligned}
    G(\mat{x}, \boldsymbol{\lambda}, \mat{q}) = 
        \begin{bmatrix}
            \mat{x} - \mat{q} + \mat{A_{act}^{\top}}\boldsymbol{\lambda} \\
            \mat{A_{act} x} - \mat{b_{act}}
        \end{bmatrix}
    \end{aligned}
\end{equation}

\textbf{Adjoint Linear System:} Applying the IFT (see Eq.~\eqref{eq:root-finding-post}) to $G$, substituting with its concrete Jacobians, noting that (simply) $\partial G / \partial q = [\mat{-I}, \mat{0}]$, and rearranging, we get:
\begin{equation}\label{eq:gradient-solve}
    \begin{aligned}
    \begin{bmatrix} \mat{I} & \mat{A_{act}}^\top\\ \mat{A_{act}} & \mat{0} \end{bmatrix} \begin{bmatrix} \mat{d\hat{x}} \\ \boldsymbol{d\lambda}^* \end{bmatrix} = \begin{bmatrix} \boldsymbol{dq} \\ \mat{0} \end{bmatrix}
    \end{aligned}
\end{equation}
In practice, $\mat{dq}$ is the backward-pass vector received during gradient backpropagation, while $\mat{d\hat{x}}$ is the gradient vector passed further upstream. Getting the gradient of Eq.~\eqref{eq:qp} thus reduces to solving Eq.~\eqref{eq:gradient-solve} with the active constraints at $\hat{\mat{x}}$.

\textbf{Efficient Gradient Solving:} We improve efficiency by block elimination. From the first row of Eq.~\eqref{eq:gradient-solve}, $\mat{d\hat{x}} = \mat{dq} - \mat{A_{act}} ^ {\top} \boldsymbol{d\lambda}^*$. Substituting into the second row, we get:
\begin{equation}\label{eq:gradient-solve-smaller}
    \begin{aligned}
        \mat{A_{act} A_{act}} ^ {\top} \boldsymbol{d\lambda}^* = \mat{A_{act} dq}
    \end{aligned}
\end{equation}
Thus, we get the gradient by first solving Eq.~\eqref{eq:gradient-solve-smaller} for $\boldsymbol{d\lambda}^*$ and then recovering $\mat{d\hat{x}}$. Furthermore, $\mat{A_{act} A_{act}} ^ {\top}$ is \emph{symmetric}, which we leverage in our implementation (see Section~\ref{sec:performance}).

\subsection{Self-Supervised Loss Function}\label{sec:unsupervised-training-loss-function}

We train without labels, treating the MILP objective from Eq.~\eqref{eq:milp} as a \emph{self-supervised signal}, with an \emph{adaptive Bernoulli variance regularizer} to enforce integral outputs. This loss provably guides models toward high-quality solutions.

\textbf{Loss Function:} Since polytope projection (see Section \ref{sec:polytope-constraint-handling-layer}) ensures that each $\hat{\mat{x}} \in \mathcal{P}$, we devise a per-sample loss:
\begin{equation}\label{eq:energy}
    \mathcal{L}(\hat{\mat{x}}) = \frac{\mat{c}^\top \hat{\mat{x}}}{\|\mat{c}\|_1} + \frac{\rho}{|\mathcal{I}|} \cdot \sum_{i \in \mathcal{I}}p(\hat{x}_i)
\end{equation}
where the first term is the normalized objective value of $\hat{\mat{x}}$ (see Eq.~\eqref{eq:milp}), and the second term charges a \textit{price} $\rho \in \mathbb{R}$ per unit of mean integer violation, with $p : \mathbb{R} \mapsto \mathbb{R}$ measuring how far each component $i \in \mathcal{I}$ of $\hat{\mat{x}}$ is from being an integer.
For ease of presentation, we use a scalar $\rho$. The exactness argument and update rule below extend directly to per-variable prices $\rho_i$, for PAQs needing fine-grained integrality pressure. For training model parameters $\theta$, we average the loss over a batch $B$: $L_B(\theta) = \frac{1}{|B|}\sum_{\mat{\hat{x}} \in B} \mathcal{L}(\mat{\hat{x}})$.

\textbf{Integrality Loss:} Since each $\hat{x_i} \in [0, 1]$, a convenient, smooth choice of $p(\cdot)$ is $p(x) = x \cdot (1 - x)$ as shown in Figure~\ref{fig:framework} (top right).
In the $[0, 1]$ range, $p(x)$ takes its global maximum and minimum at 0.5 and 0/1, respectively. 
It is a special case of an \emph{integrality penalty} \cite{ichikawa2024controlling}. If we interpret each integer-constrained component $\hat{x}_i : i \in\mathcal{I}$ as the parameter of a Bernoulli random variable $X_i \sim \mathrm{Bernoulli}(\hat{x}_i)$, then $\mathrm{Var}(X_i) = p(\hat{x}_i)$ and the penalty term in Eq.~\eqref{eq:energy} equals the \emph{expected Bernoulli variance} of these outputs per sample.

\textbf{Why it Works:} Let $v(\hat{\mat{x}}) = \frac{1}{|\mathcal{I}|}\sum_{i \in \mathcal{I}} p(\hat{x}_i)$ be the mean integer violation and $f^\star = \mat{c}^\top \mat{x}^\star / \|\mat{c}\|_1$ the normalized optimum. Adapting a classical equivalence between 0-1 integer programming and concave minimization~\cite{raghavachari1969connections,kalantari1982penalty}, the Bernoulli-variance penalty is \emph{exact}: for every feasible PAQ there is a finite $\rho^*$ such that, for all $\rho > \rho^*$, the global minimizers of $\mathcal{L}(\cdot)$ over $\mathcal{P}$ are exactly the optimal solutions of Eq.~\eqref{eq:milp}. That is, \textit{a finite $\rho$ suffices to make minimizing the loss equivalent to solving the PAQ}. Proof in short: as $p(\cdot)$ is concave, $\mathcal{L}(\cdot)$ is minimized at a vertex of $\mathcal{P}$, and an integer-infeasible vertex can undercut $f^\star$ by at most the normalized integrality gap ($\le 1$ by our $\|\mat{c}\|_1$ normalization) while paying at least $\rho\, v_{\min}$, where $v_{\min} > 0$ is the minimum value of $v(\cdot)$ at such vertices, hence $\rho^* \le 1/v_{\min} < \infty$. Moreover, since $\mathcal{L}(\cdot) \ge f^\star$ on $\mathcal{P}$ already at $\rho = \rho^*$, raising $\rho$ beyond $\rho^*$ adds at least $(\rho - \rho^*)\,v(\hat{\mat{x}})$. So if $\mathcal{L}(\hat{\mat{x}}) \le f^\star + \varepsilon_v$, then $v(\hat{\mat{x}}) \le \varepsilon_v/(\rho - \rho^*)$ and the normalized objective lies in $[f^\star - \rho^*\varepsilon_v/(\rho - \rho^*),\ f^\star + \varepsilon_v]$. These bounds collapse to exact integrality and optimality as $\varepsilon_v \to 0$ and, being linear in $\varepsilon_v$, carry over to batch averages, with $\rho^*$ as the batch maximum. That is, \textit{lower $L_B$ provably means closer-to-integral, closer-to-optimal outputs}.

\textbf{Dynamic Pricing:} 
Inspired by reinforcement learning \cite{haarnoja2018soft,geng2025differentiable}, we frame the adjustment of $\rho$ as an \emph{optimal control problem}, updating per epoch $t > 0$, with $\rho_0 = \rho_{\mathrm{init}}$:
\begin{equation}\label{eq:rho}
    \rho_t = \max\{0,\ \rho_{t-1} + \eta \cdot (\mathrm{viol}_t - p(\mathrm{tol}))\}
\end{equation}
where $\mathrm{viol}_t = \frac{1}{|\hat{\mathcal{X}}_t|}\sum_{\hat{\mat{x}} \in \hat{\mathcal{X}}_t} v(\hat{\mat{x}})$ averages the mean integer violation $v(\cdot)$ over $\hat{\mathcal{X}}_t$, the set of all model outputs in epoch $t$. $\rho_{\mathrm{init}}$ is an initial price, $\eta \in \mathbb{R}$ its learning rate, and $\text{tol} \in [0, 0.5]$ a level of integer feasibility as absolute deviation. $\rho$ acts as a \textit{Lagrange multiplier} for the constraint $\mathrm{viol} \le p(\mathrm{tol})$ \cite{fioretto2021lagrangian}, Eq.~\eqref{eq:rho} performs dual ascent on it, and $p(\cdot)$'s exactness guarantees that a finite multiplier suffices. Starting from $\rho_{\mathrm{init}} = 0$, the objective moves from the convex Linear Programming (LP) relaxation toward the MILP itself. The hyperparameters $\eta$, $\rho_{\mathrm{init}}$, and $\mathrm{tol}$ scale similarly across problems, as the two terms in Eq.~\eqref{eq:energy} have a maximum magnitude of 1 and 0.25, respectively, which renders tuning easy: $\rho_{\mathrm{init}} = 0$, $\eta = 0.1$, and $\text{tol} = 0.01$ usually work well.

\subsection{Sequential Spherical Shell Search}\label{sec:inference-algorithm}
At inference, the model output $\mat{\hat{x}}$ yields a plan that prunes the search space. We unify two foundational strategies: integer variable \textit{fixing} \cite{bello2016neural} and neighborhood \textit{search} \cite{fischetti2003local,han2023gnn} which restricts the search space around a chosen center. Both confine the solver to a ring-shaped region around the prediction, a \textit{spherical shell} in Hamming distance (see Figure~\ref{fig:framework}), where fixing shrinks its radii to zero while search widens them. Our iterative search first fixes as much of $\mat{\hat{x}}$ as possible to quickly obtain a good solution, and then searches progressively larger shells around the prediction, as in \textit{trust region} methods \cite{kochenderfer2019algorithms}.

\begin{algorithm}[!t]
\caption{Sequential Spherical Shell Search (4S)}\label{alg:s4}
\begin{algorithmic}[1] \small
\Procedure{SeSphShSe}{\textit{model}, \textit{time}, $\mat{\hat{x}}$, $\kappa$, $\delta=2$, $\tau=0.3$}
    \State $\mat{x_c} \gets \mat{\hat{x}}$; \ $x_{c,i} \gets \mathbbm{1}[\hat{x}_i \ge 0.5]\ \ \forall i \in \mathcal{I}$ \Comment{1. Repair} \linelabel{code:repair-start}
    \State $\mat{\tilde{x}} \gets \text{model.relax().argmin}(\Delta(\mat{x}, \mat{x_c}))$
    \State $\mathcal{F} \gets \{i \in \mathcal{I} : \tilde{x}_i = x_{c,i}\}$ \linelabel{code:elastic}
    \While{model.infeasible($\mat{x}_{\mathcal{F}} {=} \mat{x}_{c,\mathcal{F}}$)} \Comment{Unfix if infeasible}
        \State $\mathcal{F} \gets \mathcal{F} \setminus \text{model.iis}(\mat{x}_{\mathcal{F}} {=} \mat{x}_{c,\mathcal{F}})$ \linelabel{code:iis}
    \EndWhile
    \State $\mat{x^*} \gets \text{model.solve}(\mat{x}_{\mathcal{F}} {=} \mat{x}_{c,\mathcal{F}})$ \linelabel{code:repair-end}
    \State $\mat{\bar{c}} \gets \text{model.reduced\_costs}(\mat{x}_{\mathcal{I}} {=} \mat{x}^*_{\mathcal{I}})$ \Comment{2. Refine} \linelabel{code:refine-start}
    \State $\mathcal{K} \gets \{i \in \mathcal{F} : \bar{c}_i \, (1 - 2x^*_i) \ge 0\}$ \Comment{Unfix if suboptimal}
    \If{model.size($\mat{x}_{\mathcal{K}} {=} \mat{x}^*_{\mathcal{K}}$) $\le \tfrac{1}{2}\,$model.size()}
        \State $\mat{x^*} \gets \text{model.solve}(\mat{x}_{\mathcal{K}} {=} \mat{x}^*_{\mathcal{K}},\ \text{start}{=}\mat{x^*},\ \text{t}{=}\tau\,\text{time.limit()})$
    \EndIf \linelabel{code:refine-end}
    \State $r_{\text{lb}} \gets 0$; \ $r_{\text{ub}} \gets \max(\lceil \kappa \cdot |\mathcal{I}| \rceil,\ \Delta(\mat{x^*}, \mat{x_c}))$ \Comment{3. Radiate} \linelabel{code:radiate-start}
    \While{time.remains() \textbf{and} $r_{\text{lb}} \le |\mathcal{I}|$} \linelabel{code:termination}
        \State $\mat{x^*} \gets \text{model.solve}(r_{\text{lb}} \le \Delta(\mat{x}, \mat{x_c}) \le r_{\text{ub}},\ \text{start}{=}\mat{x^*})$
        \State $r_{\text{lb}},\ r_{\text{ub}} \gets r_{\text{ub}} + 1,\ \delta \cdot r_{\text{ub}}$ \Comment{Expand shell} \linelabel{code:radiate-end}
    \EndWhile
    \State \Return $\mat{x^*}$
\EndProcedure
\end{algorithmic}
\end{algorithm}

\textbf{Algorithm:} \emph{Sequential Spherical Shell Search} (4S, pronounced ``force'') in Algorithm~\ref{alg:s4} works on the solver's \textit{model} object under a \textit{time} budget. A call model.solve($C$, start=$\mat{x^*}$) temporarily adds the constraints $C$ to \textit{model} and returns the best solution found within time t (remaining time by default), or the incumbent $\mat{x^*}$ (best solution so far) if none is better. The solver uses $\mat{x^*}$ as a warm start and its objective value for pruning. All solver calls, including LP and \textit{Irreducible Infeasible Subsystem (IIS)} computations, are capped at the remaining time. We write $\mat{x}_{\mathcal{F}} = \mat{y}_{\mathcal{F}}$ for fixing $x_i = y_i$ for all $i \in \mathcal{F}$, and $\Delta(\mat{x}, \mat{y}) = \sum_{i \in \mathcal{I}} |x_i - y_i|$ for the number of binary variables in which $\mat{x}$ and $\mat{y}$ differ. 4S has three steps:

\textbf{1. Repair} (lines~\ref{code:repair-start}--\ref{code:repair-end}): To find a good solution quickly by variable fixing, we round integer variables in $\mat{\hat{x}}$ to obtain $\mat{x_c}$, and then \textit{repair feasibility} by first solving an \emph{elastic} LP \cite{chinneck2008feasibility}, the LP relaxation with objective $\Delta(\mat{x}, \mat{x_c})$. Its solution $\mat{\tilde{x}}$ is the LP-feasible point closest to $\mat{x_c}$. Only the variables $\mathcal{F}$ unchanged in $\mat{\tilde{x}}$ (line~\ref{code:elastic}) remain fixed. We then unfix the variables of IISs \cite{chinneck2008feasibility}, minimal sets of conflicting constraints and fixings, until the problem is feasible (line~\ref{code:iis}). IIS computation, implemented with a series of feasibility checks \cite{chinneck1991locating,guieu1999analyzing}, is built into most MILP solvers \cite{gurobi}. The restricted problem quickly yields a first incumbent $\mat{x^*}$.

\textbf{2. Refine} (lines~\ref{code:refine-start}--\ref{code:refine-end}): Some variables in $\mathcal{F}$ may still be fixed to suboptimal values. We \textit{refine optimality} by estimating the effect of flipping each binary variable in $\mat{x^*}$ on the objective value. As the objective vector $c$ is generally insufficient for this, we fix all binary variables to $\mat{x^*}$, solve the remaining LP over the continuous variables, and use the \textit{reduced cost} $\bar{c}_i = c_i + \mat{a}_i^\top \boldsymbol{\lambda}$, with $\mat{a}_i$ the $i$-th column of $\mat{A}$ and $\boldsymbol{\lambda} \geq \mat{0}$ the optimal duals: combining the effect of each variable flip with its continuous response. Without continuous variables, $\bar{c}_i = c_i$ and no LP is needed. Variables $\mathcal{K} \subseteq \mathcal{F}$ whose flip would not improve the objective stay fixed, and we solve the resulting problem, similar to Kernel Search \cite{angelelli2010kernel}, for at most a fraction $\tau$ of the time limit. We skip this solve unless fixing $\mathcal{K}$ at least halves the problem size ($\text{nnz}(\mat{A})$) after model reduction to avoid redundancy with the next step.

\textbf{3. Radiate} (lines~\ref{code:radiate-start}--\ref{code:radiate-end}): Finally, we search a sequence of non-overlapping, progressively larger shells $r_{\text{lb}} \le \Delta(\mat{x}, \mat{x_c}) \le r_{\text{ub}}$ that \textit{radiate around a center}, $\mat{x_c}$, warm-starting with $\mat{x^*}$. Intuitively, each shell prunes the search space by only allowing $r_{\text{lb}}$ to $r_{\text{ub}}$ binary variable flips. The first shell is the Hamming ball of radius $r_{\text{ub}} = \lceil \kappa \cdot |\mathcal{I}| \rceil$ for a chosen $\kappa \in [0, 1]$, enlarged to contain $\mat{x^*}$. Subsequent shells start at $r_{\text{ub}}$ and grow by a factor $\delta > 1$. They cover all distances $0, \ldots, |\mathcal{I}|$ from $\mat{x_c}$ without overlap, thus covering the entire search region given enough time, \textit{guaranteeing an optimal solution} if the \textit{model} is feasible.

\textbf{Customization:} Repair-refine is one choice among many primal heuristics for finding good incumbents quickly, whose effectiveness is known to vary across problem classes \cite{fischetti2010heuristics}. We designed it to work well across problems and use it in our main experiments, but 4S does not depend on it: any steps that yield an incumbent $\mat{x^*}$ can extend or replace repair-refine, e.g., to exploit a warm start or problem structure. As long as radiate follows, 4S keeps its optimality guarantee and its core idea, a search ordered by distance to the prediction. Section~\ref{sec:exp-solution-quality} evaluates two such customizations, \textit{roam} and \textit{ratify}.

\section{Polytope Projection Implementation}
\label{sec:performance}
This section describes our scalable implementation of the polytope projection layer from Section \ref{sec:polytope-constraint-handling-layer}.

\textbf{Requirements:} Our polytope projection layer's \emph{forward pass} takes a batch of vectors---with sample-specific, \emph{heterogeneous lengths}---from the upstream neural network, and projects those vectors onto sample-specific polytopes, which we aim to avoid doing repeatedly from scratch. With a controlled learning rate, the input point $\mat{q}$ of each problem, and thus its solution, only varies little between epochs, with all other terms in Eq.~\eqref{eq:qp} being \emph{constant}. Previous solutions thus provide a strong \emph{warm start}. Quadratic solving is also \emph{compute-intensive}, so \emph{distributed computation} aware of warm-starting can improve throughput. On the \emph{backward pass}, we only need gradients w.r.t. each problem's \emph{learnable} input $\mat{q}$.

\textbf{OSQP Solver:} Classical quadratic programming solvers solve dense KKT systems per iteration \cite{kochenderfer2019algorithms}, terminating in few iterations, but rarely scaling beyond a few thousand variables and constraints. \emph{First-Order} methods \cite{beck2017first} avoid \emph{second-order} derivatives, amortize or eliminate linear system solving, readily support warm-starting, and quickly converge to approximate solutions on large problems \cite{huang2025restarted,applegate2021practical}. For Eq.~\eqref{eq:qp}, we use the mature, open-source \emph{OSQP (Operator Splitting Quadratic Program)} solver \cite{stellato2018osqp}, based on the \emph{Alternating Direction Method of Multipliers (ADMM)} algorithm \cite{glowinski2014alternating}.

\begin{table*}[ht!]
\centering \small \setlength{\tabcolsep}{11.4pt}
\caption{Mean problem sizes, rounded to nearest integer, before and after Gurobi presolving.}
{\setlength{\aboverulesep}{0pt}\setlength{\belowrulesep}{0pt}\renewcommand{\arraystretch}{1.2}%
\begin{tabular}{l|cc|cc|cc|cc}
\toprule
& \multicolumn{2}{c|}{SC} 
& \multicolumn{2}{c|}{IS} 
& \multicolumn{2}{c|}{CA} 
& \multicolumn{2}{c}{UC} \\
\cline{2-9}
& Original & Presolved 
& Original & Presolved 
& Original & Presolved 
& Original & Presolved \\
\midrule
Variables & \num{60000} & \num{43944} & \num{6000} & \num{6000} & \num{4000} & \num{3990} & \num{256704} & \num{187524}\\
Constraints & \num{60000} & \num{57277} & \num{89847} & \num{81942} & \num{4486} & \num{4485} & \num{308912} & \num{201997}\\
Non-zeros & \num{240000} & \num{196526} & \num{179644} & \num{168375} & \num{57208} & \num{57206} & \num{1244018} & \num{945820}\\
\bottomrule
\end{tabular}}
\label{tab:problem-sizes}
\end{table*}

\textbf{OSQP Limitations:} While OSQP's Python API already includes a DOL for PyTorch, here, it has \emph{four limitations}: it (1) assumes that inputs have \emph{homogeneous dimensions}, (2) does not support warm-starting forward or backward solver runs for problems already seen, which makes it impractical for our problem sizes, (3) lacks support for distributed solving on multiple nodes during the forward pass, limiting throughput, and (4) finds the gradients w.r.t. \emph{all} parameters of the quadratic programs during the backward pass, which is generic, but inefficient since we only need the gradient w.r.t. $\mat{q}$.

\textbf{Single-Node Forward Pass:} Overhauling OSQP's DOL, we enabled heterogeneous batch solving (addressing (1)) by making the layer function \emph{variadic}---instead of taking a fixed number of stacked matrices---using an autograd \emph{Function} closure to return the gradient of each input, which PyTorch handles natively. Supporting cross-epoch warm-starting (addressing (2)) requires unique IDs for the training samples, indexing \emph{solver workspace objects} holding the warm-start information. On a single node, we run the batch of solves of the forward pass through a persistent thread pool, using OSQP's \emph{Intel Math Kernel Library (MKL)} CPU backend. OSQP's CUDA backend is not designed for batched solving but geared for individual, large problems \cite{osqp-gpu}, so we use it only for \emph{inference}.

\textbf{OSQP Settings:} High-precision solves are not worth the extra effort, when an approximate solution suffices to provide useful descent directions. For useful warm starts though, tolerances should not be set \emph{too high}, as an inaccurate warm start can \textit{harm} performance on highly-constrained problems. Setting OSQP's \emph{relative and absolute} feasibility tolerances to $10^{-3}$ was a good default, though the true ``sweet spot'' likely differs per model and dataset. As we rescale each of Eq.~\eqref{eq:qp}'s constraints to unit $\ell_2$-norm, this tolerance means the same on every dataset. To mitigate straggling solves, we sometimes cap ADMM iterations, high enough to ensure that OSQP quickly catches up on solver tolerances across epochs. Of OSQP's \emph{direct} and \emph{indirect} linear system solvers, we generally found the indirect one, based on the \emph{Conjugate Gradient} method, to work best for large-scale problems, and the direct one for small and/or tightly-constrained problems.

\begin{figure}[!t]
  \centering
  \includegraphics[width=0.99\linewidth]{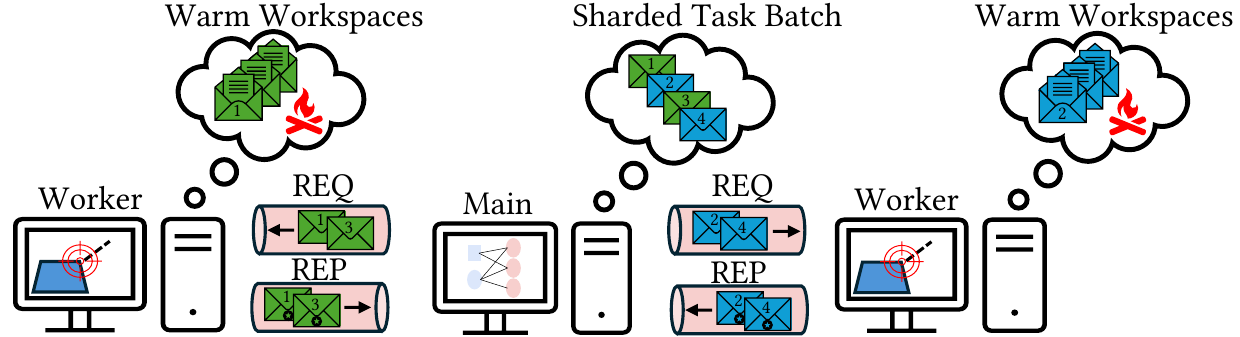}
  \caption{Distributed solving: the main node dispatches tasks with fixed task-worker affinity (blue/green), and workers solve them with warm workspaces.}\label{fig:distributed}
\end{figure}

\textbf{Distributed Solving:} To support distributed solver runs on the forward pass (addressing (3)), we use \emph{ZeroMQ} \cite{hintjens2011omq}, a broker-free \emph{message queue}, to transfer problems from the main node to $K$ worker nodes running solves in local thread pools. To ensure good warm-starting behavior and minimize data traffic---while minding the \emph{unbiasedness assumption} of stochastic optimizers \cite{prince2023understanding}---we employ \emph{affinity-based sharding}: each worker is assigned a fixed, mutually-disjoint subset, or \emph{shard}, of sample IDs, so each problem is always solved by the same worker, where its warm-started workspace is. When generating batches, we then sample randomly and proportionally from these $K$ shards, and dispatch problems to their assigned workers (see Figure~\ref{fig:distributed}). A sample is equally likely to appear in every batch $B^{(b)}$ (unbiased) if each shard $i$ contributes $\mu_i^{(b)}$ uniformly drawn samples such that $\mu_i^{(b)} / \nu_i = |B^{(b)}| / N$ for all $i \in \{1, \ldots, K\}$, where $\nu_i$ is the number of samples in shard $i$ and $N$ the number of training samples. To avoid divisibility issues on $N$, $|B|$, and $\nu_i$, we fix a schedule in which each batch $b$ takes $\mu_i^{(b)}$ samples per shard, obtained by rounding the proportional shares $|B^{(b)}|\, r_i^{(b)} / \sum_j r_j^{(b)}$ with the largest-remainder (Hamilton) method \cite{balinski2010fair}, so that $\sum_i \mu_i^{(b)} = |B^{(b)}|$. Here, $r_i^{(b)}$ counts the still-unused samples in shard $i$. All shards are therefore balanced, and each epoch visits every sample exactly once.
Since each worker is assigned a fixed set of problem IDs, we only send the complete problem descriptors once during training, and subsequently just a batch of $\mat{q}$'s and their IDs, in both cases serialized as raw NumPy \emph{memoryview} buffers in one multi-part message through an open socket, using ZeroMQ's \textit{Request-Reply} pattern.

\textbf{Backward Pass:} On the backward pass (addressing (4)), we only find gradients w.r.t. $\mat{q}$. Since the linear system is symmetric, we use the \emph{Minimal Residual Method (MINRES)} \cite{paige1975solution} for solving Eq.~\eqref{eq:gradient-solve-smaller}, an iterative algorithm based on matrix-vector products that supports warm-starting the backward solves with $\boldsymbol{d\lambda}^*$ solutions, and approximating the gradient to a tolerance. Since the backward solves are inexpensive, we run them locally, using SciPy's sparse MINRES.

\textbf{Inference:} Besides using OSQP's CUDA backend for each solve, we use $\mat{q}$ (see Eq.~\eqref{eq:binary-concrete-logistic-normal}) to warm-start OSQP at inference. %

\section{Experiments}\label{sec:experiments}
We evaluate \solution{} against baselines in terms of solution quality over time, resource consumption, and scalability. 

\subsection{Experimental Setting}

\textbf{Hardware:} We run all training and inference on \emph{one main node} with two Intel(R) Xeon(R) Gold 6430 32-core CPUs @ 2.10\,GHz, 1 TB RAM, and three NVIDIA H100 GPUs, and \emph{four worker nodes} for distributed solving, each with an AMD EPYC 7443P 24-core CPU @ 2.85\,GHz and 256 GB RAM.

\textbf{Combinatorial Datasets:} We generated three challenging datasets of canonical combinatorial problems, here treated as PAQs, with distinct combinatorial constraints: \emph{Combinatorial Auction (CA)} handles \emph{overlapping allocations} among differently weighted market bids, \emph{Maximum Independent Set (IS)} handles \emph{conflict-free selections} on graphs, and \emph{Set Cover (SC)} handles \emph{coverage requirements} across sets. CA and IS were generated with the Ecole library \cite{prouvost2020ecole}, and SC by our custom generator, inspired by the hardest SC instances from the MILPBench suite \cite{ye2025milpbench}. We generate 400 instances per dataset, 240 for training, 60 for validation, and 100 for evaluation, noting that our problem sizes (Table \ref{tab:problem-sizes}) substantially pressure high-end hardware, and that prior studies attained good out-of-sample performance with similar dataset sizes \cite{han2023gnn,geng2025differentiable,liu2025apollo,huang2024contrastive}.

\textbf{UC Dataset:} To cover the mixed-integer case and evaluate our method in a rolling-horizon setting with incremental solving, we generate a fourth, equally sized dataset of UC problems with PyPSA~1.3 \cite{brown2018pypsa} and PyPSA-Eur (v2026.08) \cite{horsch2018pypsaeur}, based on 34 countries of the European grid. Weather-driven wind and solar availability and demand are those of April 2023, a challenging shoulder-season month, while the generation fleet and costs follow PyPSA-Eur's 2030 assumptions. We commit thermal units (nuclear, coal, lignite, combined- and open-cycle gas turbines) with PyPSA-Eur's presets (minimum up/down times, ramp limits, start-up costs, etc.): every plant of at least 100\,MW individually (602 units), while smaller plants are aggregated per bus and technology and dispatched continuously, without binary commitment decisions. We also add status-coupled \textit{spinning reserves} per load-frequency-control (LFC) block, sized as 2\% of load plus 2\% of available renewables plus the capacity of the LFC block's largest plant \cite{eu2017sogl}. Each instance is a \textit{48-hour window at hourly resolution}, rolled forward by one hour. Its \textit{initial conditions} (generator on/off status, up-/down-time history, storage levels, etc.) are the state the previous window's solution implements in its first hour, as each instance would otherwise unrealistically start with all generators ready and storage full. We thus generate instances in four parallel \textit{chains}, each starting from a neutral state with all units free and discarding 24 \textit{burn-in windows} before keeping 100 instances from a settled state. To keep generation tractable, only a chain's first window is solved in full. Later windows fix their commitments to the previous window's plan, except in the last 12 hours, and re-optimize everything else. As each window must be solved before the next one's initial conditions can be defined, this sequential coupling limits the practical difficulty achievable by this dataset. Nonetheless, it lets us evaluate runtime (including solution latency) and memory consumption on problems with $\mathcal{O}(10^5)$ variables and constraints, \textit{more than one order of magnitude larger} than previously demonstrated by our ML baselines. For information parity, main experiments use the actual demand and renewable availability, without warm starts for any method, while a rolling-window scenario with warm starts and noisy forecasts is evaluated separately.

\begin{figure*}[ht]
  \centering
  \includegraphics[width=0.99\linewidth]{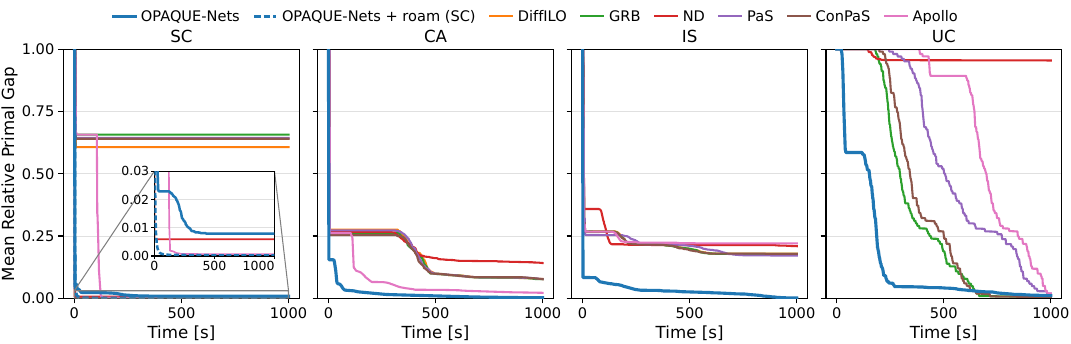}
  \caption{Primal solution quality over time for each method on each dataset.}\label{fig:solution-quality}
\end{figure*}

\begin{table*}[!t]
\centering 
\caption{Mean Primal Integral over all test cases $\overline{\text{PI}}$ and their 90th-percentile worst cases $\text{PI}_{90}$. DiffILO only supports ILP, hence `-' at UC. `+ roam’: OPAQUE-Nets with the SC-specific roam step (Section~\ref{sec:exp-solution-quality}).}
\small  \setlength\tabcolsep{7.3pt}
{\setlength{\aboverulesep}{0pt}\setlength{\belowrulesep}{0pt}\renewcommand{\arraystretch}{1.2}%
\begin{tabularx}{\linewidth}{l|>{\centering\arraybackslash}X>{\centering\arraybackslash}X|>{\centering\arraybackslash}X>{\centering\arraybackslash}X|>{\centering\arraybackslash}X>{\centering\arraybackslash}X|>{\centering\arraybackslash}X>{\centering\arraybackslash}X}
\toprule
& \multicolumn{2}{c|}{SC} & \multicolumn{2}{c|}{IS} & \multicolumn{2}{c|}{CA} & \multicolumn{2}{c}{UC} \\
\cmidrule{2-3} \cmidrule{4-5} \cmidrule{6-7} \cmidrule{8-9}
 & $\overline{\text{PI}}$ & $\text{PI}_{90}$ & $\overline{\text{PI}}$ & $\text{PI}_{90}$ & $\overline{\text{PI}}$ & $\text{PI}_{90}$ & $\overline{\text{PI}}$ & $\text{PI}_{90}$ \\
\midrule
OPAQUE-Nets & 0.0128 & 0.0140 & \textbf{0.0299} & \textbf{0.0377} & \textbf{0.0167} & \textbf{0.0248} & \textbf{0.1444} & \textbf{0.1994} \\
\quad + roam (SC) & \textbf{0.0018} & \textbf{0.0024} & - & - & - & - & - & - \\
\midrule
DiffILO & 0.6083 & 0.6154 & 0.2106 & 0.2338 & 0.1679 & 0.1889 & - & - \\
GRB & 0.6586 & 0.6678 & \underline{0.2097} & 0.2332 & 0.1621 & 0.1804 & \underline{0.3460} & \underline{0.5632} \\
ND & \underline{0.0059} & \underline{0.0065} & 0.2316 & 0.2462 & 0.1982 & 0.2183 & 0.9628 & 1.0000 \\
PaS & 0.6452 & 0.6533 & 0.2111 & \underline{0.2273} & 0.1668 & 0.1841 & 0.5636 & 0.8655 \\
ConPaS & 0.6421 & 0.6511 & 0.2098 & 0.2320 & 0.1586 & 0.1798 & 0.3825 & 0.5791 \\
Apollo & 0.0742 & 0.0769 & 0.2324 & 0.2435 & \underline{0.0692} & \underline{0.0818} & 0.7166 & 0.9385 \\
\bottomrule
\end{tabularx}}
\label{tab:pi}
\end{table*}

\textbf{Presolving:} We \textit{presolve} all datasets upfront with Gurobi 12.0.3. This quick rewrite merges or removes redundant variables and constraints, forming a smaller, solution-equivalent model. Table~\ref{tab:problem-sizes} shows each dataset's mean number of variables, constraints, and non-zeros in $\mat{A}$ (what GNNs and sparse matrix operations scale with) before and after presolving.

\textbf{Baselines:} First, we compare with \emph{Gurobi (GRB)} \cite{gurobi}, a state-of-the-art commercial solver, substantially outperforming open-source alternatives like SCIP \cite{ye2025milpbench,geng2025differentiable}, to assess whether our method can improve the solving process. For fairness, we set Gurobi's \emph{MIPFocus} parameter to 1, emphasizing finding better solutions faster over proving optimality. Second, we use the two foundational supervised ML frameworks, \emph{Neural Diving (ND)} \cite{nair2020solving} and \emph{Predict-and-Search (PaS)} \cite{han2023gnn}, their two most state-of-the-art descendants, \emph{Apollo-MILP (Apollo)} \cite{liu2025apollo} and \emph{Contrastive Predict-and-Search (ConPaS)} \cite{huang2024contrastive}, as well as \emph{DiffILO} \cite{geng2025differentiable}, the most prominent self-supervised ML framework, which only supports Integer Linear Programs (ILPs), MILPs without continuous variables. We implement DiffILO and PaS with code from the original repositories \cite{gnnpas_code,l2odiffilo_code}, ND from the MILPBench library \cite{milpbench_code}, and Apollo and ConPaS from the MILP-X library \cite{milpx_code}, all based on PyTorch and PyTorch Geometric. To prevent out-of-memory errors, I/O bottlenecks, and impractical runtimes, we rewrote baselines' dense linear algebra on $\mat{A}$ to sparse, differentiable operations, and Python loops to vectorized operations where possible.

\textbf{Metrics:} We use the \emph{Relative Primal Gap (RPG)}, a staple metric in optimization literature \cite{neal2011distributed,kuhn2013nonlinear}, to evaluate solution quality independently from individual problem scaling: $\text{RPG}(\mathrm{obj}, \mathrm{bks}) = \min\{1, |\mathrm{obj} - \mathrm{bks}| / (|\mathrm{bks}| + 10^{-10})\}$, where $\mathrm{obj}, \mathrm{bks} \in \mathbb{R}$ are the \emph{objective value} of a feasible solution and the \emph{best known solution} of the problem, respectively. Without a feasible solution, the RPG is $1$, as for solutions with a gap of $100\%$ or more, such that $\text{RPG} \in [0, 1]$, as in prior work \cite{berthold2013measuring}. To capture both solution quality and speed in a single number, we use the \emph{Primal Integral (PI)} \cite{berthold2013measuring}, the RPG of the best solution found so far, averaged over the time limit $T_{\max}$:
\begin{equation}\label{eq:primal-integral}
    \mathrm{PI} \;=\; \frac{1}{T_{\max}} \int_0^{T_{\max}} \text{RPG}\big(\mathrm{obj}(t), \mathrm{bks}\big)\, dt
\end{equation}
where $\mathrm{obj}(t)$ is the objective value of the best solution the evaluated method found by time $t$. Thus, $\mathrm{PI} \in [0, 1]$, and lower means ``better solutions faster''. To evaluate efficiency, we measure total training \emph{runtime} and \emph{maximum memory usage} on GPU and CPU over the course of training, the latter memory metrics on a local 100-epoch micro-benchmark run holding the entire state to avoid interfering with worker performance.

\textbf{Training Data Collection:} Training the supervised ML baselines and evaluating the RPG metric require approximate solutions to the training and evaluation problems, respectively. We run these solves in parallel on a Dask (version 2025.9.1) cluster \cite{rocklin2015dask}, with the scheduler on the main node and 1 task per physical core on the four worker nodes, using Gurobi with 1 thread per solve and a 1-hour time limit. We again set \emph{MIPFocus = 1}, and use \emph{PoolSearchMode = 2} and \emph{PoolSolutions = 500}, which make Gurobi save a pool of the top-500 solutions found, as used by the supervised ML baselines. %

\textbf{Training and Inference:}
We train each ML model for \num{1000} epochs and evaluate the one with the best validation score. To make enough GNN layers practical on our hardware and to maximize training throughput, we used PyTorch's \emph{gradient checkpointing} (GCP) for all datasets except CA, combined with \emph{Automatic Mixed Precision} (AMP) training (\emph{bfloat16}) for UC. These tricks were applied uniformly across all ML methods, keeping the original semantics of each method intact. We use OSQP 1.1.0 for the polytope projection layer. During \solution{} training, we use indirect solving, $\mat{W} = \mat{I}$ in Eq.~\eqref{eq:qp}, and scalar $\rho$ in Eq.~\eqref{eq:energy} on all datasets except UC, where we use direct solving instead, $w_j = 100$ for $j \in \mathcal{I}$, and per-variable pricing (Section \ref{sec:unsupervised-training-loss-function}), with an ADMM iteration cap of 100 (Section \ref{sec:performance}). On CA, we use per-variable pricing instead. At inference, each method runs its pipeline per evaluation sample, handing transformed MILP models to Gurobi with a \emph{1000-second time limit} and \emph{MIPFocus = 1}. To speed up evaluation, we parallelize the solves with one task per physical core, while a single model server process receives individual samples in a queue for inference, avoiding redundant model copies. Per-sample time measurements exclude queue waiting time. %

\textbf{Artifacts:} A reproducibility package with the code for data generation, label collection, all methods (incl. hyperparameters), experiments, and analyses is available at: \href{https://github.com/mmoesm/opaque-nets-reproducibility}{https://github.com/mmoesm/opaque-nets-reproducibility}.

\subsection{Solution Quality}\label{sec:exp-solution-quality}

Figure~\ref{fig:solution-quality} shows the mean RPG over time per dataset and method. Table~\ref{tab:pi} condenses each curve into the mean PI over all test instances, $\overline{\text{PI}}$, and its 90th percentile, $\text{PI}_{90}$, which averages over the 10\% worst cases (largest PIs), evaluating robustness. \solution{} finds feasible solutions for all test instances with the lowest $\overline{\text{PI}}$ on IS, CA, and UC, \statPIvsBestIS\texttimes{}, \statPIvsBestCA\texttimes{}, and \statPIvsBestUC\texttimes{} lower than the corresponding runner-ups. Compared to Gurobi, \solution{} reduces $\overline{\text{PI}}$ by \statPIvsGRBMin\texttimes{} (\statPIvsGRBMinDataset{}) to \statPIvsGRBMax\texttimes{} (\statPIvsGRBMaxDataset{}). On these datasets, the same holds for the worst cases: \solution{}'s $\text{PI}_{90}$ is below every baseline's $\overline{\text{PI}}$. Measured against the \emph{1-hour} solves from data collection, \solution{} finds better solutions within its 1000-second budget on \statISvsCollectCount{} IS instances, by \statISvsCollectAvgImprovementPct{}\% on average, and on \statCAvsCollectCount{} of the 100 CA instances, by \statCAvsCollectAvgImprovementPct{}\% on average. An \textit{ablation} confirms that these gains need the model’s binary assignments, not just 4S (Algorithm \ref{alg:s4}): randomly permuting each instance’s rounded prediction (same number of zeros/ones, \statAblSeeds{} seeds) raised $\overline{\text{PI}}$ by \statAblShufflePIvsPredMin--\statAblShufflePIvsPredMax\texttimes{}, falling behind vanilla Gurobi on \statAblShuffleWorseThanGRBDatasets{}, and the true prediction won on all \statAblShufflePairs{} instance--seed pairs.

\textbf{SC:} Only \solution{}, ND, and Apollo avoid getting stuck early, with a $\overline{\text{PI}}$ \statPIvsGRBSC\texttimes{} lower than Gurobi's for \solution{}. Figure~\ref{fig:solution-quality} uses an inset to zoom in on how they compare on SC. Versus vanilla \solution{}, Apollo ends with the best solutions after escaping its initial prediction-correction steps, at \statSCApolloEscape{} s on average, while ND's fixing strategy pays off faster. A small SC-specific extension of 4S, however, lets \solution{} beat both (see `+ roam (SC)’ in Figure~\ref{fig:solution-quality} and Table~\ref{tab:pi}): before repair and refine, a \textit{roam} step, inspired by neighborhood search \cite{shaw1998using,danna2005exploring}, fixes a random 30\% of the binary variables to the prediction and solves for the rest. Then, for 30\% of the time limit, it repeatedly fixes a new random 20\% to the incumbent, only where the incumbent agrees with the prediction, and solves again. \solution{}'s $\overline{\text{PI}}$ is then \statSCCustomPIvsND\texttimes{} lower than ND’s (lower on \statSCCustomPIWinsvsND{}/\statSCCustomInstances{}), and its final solutions beat Apollo’s on \statSCCustomFinalWinsvsApollo{}/\statSCCustomInstances{} instances (mean final RPG \statSCCustomFinalRPGCustom{} vs. \statSCCustomFinalRPGApollo{}).

\textbf{UC:} Gurobi must initially solve a large LP for each instance (the root LP), which poses difficulty to some methods. \solution{} finds good solutions much earlier than the baselines, with a mean RPG of \statUCRPGAtThreeHundredOPAQUENetsPct{}\% at 300\,s versus \statUCRPGAtThreeHundredGRBPct{}\% for Gurobi, yielding a \statPIvsGRBUC\texttimes{} lower $\overline{\text{PI}}$ and a \statPITailvsGRBUC\texttimes{} lower $\text{PI}_{90}$, the best of all methods. Once Gurobi has solved its root LP, it catches up: at 1,000\,s, Gurobi and ConPaS end slightly below \solution{} (\statUCFinalRPGGRBPct{}\% and \statUCFinalRPGConPaSPct{}\% versus \statUCFinalRPGOPAQUENetsPct{}\% mean RPG), as 4S works on shells close to its center.

\begin{figure}[!t]
  \centering
  \includegraphics[width=\linewidth]{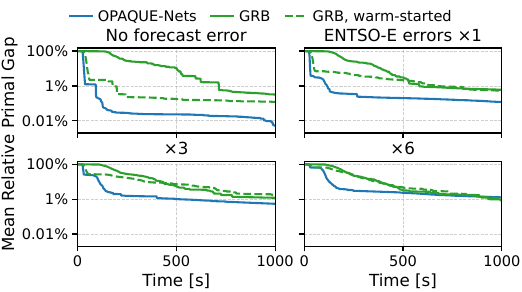}\\[0.05cm]
  \includegraphics[width=\columnwidth]{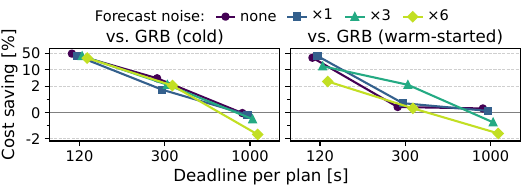}%
  \caption{Rolling-window UC benchmark per noise level, averaged over three random seeds. Top: Mean RPG over time (log scale) on \statCLWindows{} windows, all methods following the same trajectories. Bottom: Closed-loop cost savings of \solution{} vs. cold and warm-started Gurobi for different deadlines.}\label{fig:closed-loop}
\end{figure}

\begin{figure*}[ht]
  \centering
  \includegraphics[width=0.83\linewidth]{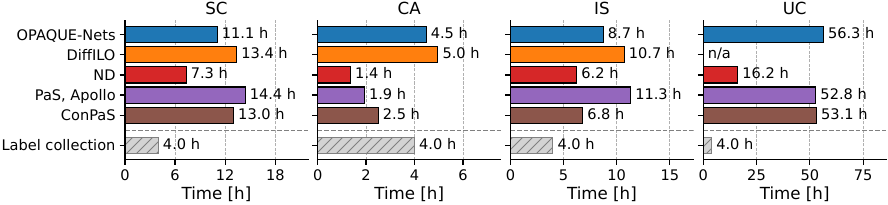}
  \vspace{-0.25cm}
  \caption{Training and wall-clock label collection time per ML method and dataset. Apollo and PaS share the same trained model.}\label{fig:time-consumption}
\end{figure*}

\textbf{ML Baselines:} Without the guarantees of 4S, all ML baselines restrict Gurobi's search through variable fixing (ND, Apollo) or a fixed neighborhood 
search around the prediction (PaS, ConPaS, DiffILO, Apollo), which can fail when the prediction is clearly infeasible. We tuned their fixing ratios and radii per dataset, often well beyond the recommendations of the original papers. Removing the fixings and neighborhoods altogether would guarantee feasible solutions, but simply reduce every baseline to Gurobi with an inference delay \cite{han2023gnn}, so we kept each search strategy intact wherever tuning found a working setting. For DiffILO, it did not: tight radii left Gurobi without any solution on the validation instances, as DiffILO’s predictions lie far outside the feasible region (e.g., accepting nearly all bids on CA), and wider ones performed no better than an unrestricted search, so DiffILO amounts to Gurobi warm-started from its prediction. Apollo’s reference implementation would abandon an instance once a prediction-correction step ends without an incumbent, leaving every UC instance unsolved, as vanilla Gurobi finds its first solution only after \statUCGRBFirstIncumbentMin{}--\statUCGRBFirstIncumbentMax{}\,s, longer than Apollo’s first time slice. We, therefore, let Apollo skip the correction of such steps, after which it successfully solves \statUCApolloSolvedCount{} of the 100 UC instances.

\textbf{Rolling-Window Optimization:} UC problems are often solved in rolling windows, where each instance has updated forecasts and a warm start from the previous time step’s solve. We benchmark how \solution{} copes in this noisy setting in comparison with Gurobi, cold or warm-started (Figure~\ref{fig:closed-loop}). As presolving breaks the 1:1 mapping of variables between instances, we trained a dedicated \solution{} model on the raw UC instances (see Table \ref{tab:problem-sizes}), with actual load and renewable availability, and the previous hour’s solution as an extra variable-node feature (Section \ref{sec:milp}). Given this strong warm start, a \textit{ratify} step replaces repair and refine in 4S (Section \ref{sec:inference-algorithm}), simply fixing the binary variables, where warm start and prediction agree. We simulate forecast errors with a noise model fitted to 2023 day-ahead load, wind, and solar forecasts from ENTSO-E’s open data platform \cite{hirth2018entsoe}: Gaussian relative errors per country, forecast type, and hour of day, correlated over hours by an AR(1) process, sampled country-wide (local errors otherwise cancel out) and anew every time step. Errors scale linearly with lead time, from zero for the current hour to the fitted level at the 48-hour horizon, times a factor of 1 (fitted day-ahead level), 3, or 6 (stress tests). All methods solve the same \statCLWindows{} consecutive hourly windows (\statCLPairedSeeds{} seeds per noise level), with the same forecasts and initial conditions from a separate rolling-window Gurobi run. Depending on noise level, \solution{} lowers the PI by \statCLPIvsGRBMin--\statCLPIvsGRBMax\texttimes{} vs.\ Gurobi and \statCLPIvsWarmMin--\statCLPIvsWarmMax\texttimes{} vs. warm-started Gurobi, winning in ${\geq}\statCLPILowerShareMin\%$ of windows (Figure \ref{fig:closed-loop}, top). In separate closed-loop runs, each method acts on its own solutions for 100 windows, so trajectories diverge, and only final operating costs (generation, start-ups, shortfall penalties, etc.) are comparable between runs with the same forecast errors (Figure~\ref{fig:closed-loop}, bottom). With 1,000\,s per plan, \solution{} matches cold Gurobi at \texttimes{}1 noise and costs up to \statCLLoopvsGRBSix\% more at \texttimes{}6, which we partly attribute to training on ground-truth load and renewables. Shorter deadlines reward speed: \solution{} delivers a plan every hour, whereas Gurobi misses up to \statCLFiveFallbacksGRBMax{} (cold) or \statCLFiveFallbacksWarmMax{} (warm-started) of 100 hours at 300 s, and up to \statCLShortFallbacksGRBMax{} or \statCLShortFallbacksWarmMax{} at 120\,s, each falling back on the latest plan’s commitments, which can leave load unserved. Shortfall penalties drive the largest savings. At 300\,s, with fewer misses, savings are at most \statCLFiveSavingvsGRBLoopMax\% per run.

\subsection{Runtime}\label{sec:time-results}
\textbf{Training Times:} Since \solution{} solves one large quadratic program per sample per epoch (i.e., \num{300000} in total), one might expect training times to be orders of magnitude slower than baselines. Figure \ref{fig:time-consumption} shows that this characteristic is not the case in practice: Even with the same GNN backbone and number of layers (see Section \ref{sec:gnn-arch}), \solution{} trains in \statTrainHoursOPAQUENetsCA{}--\statTrainHoursOPAQUENetsUC{} hours, faster than the slowest other ML method on SC, CA, and IS, and at most \statTrainvsSlowestMax\texttimes{} slower than it on \statTrainvsSlowestMaxDataset{}. By training particularly lightweight models, ND is consistently faster, by up to \statTrainvsFastestMax\texttimes{} on \statTrainvsFastestMaxDataset{}, similarly outpacing other baselines. In addition, \solution{} needs no labels, whereas all supervised baselines require label collection, taking about \statCollectHours{} hours per dataset on our cluster (\statCollectSlots{} parallel solves, \textit{\statCollectCoreHours{} core-hours}), with each solve running until the time limit.

\begin{figure}[!t]
  \centering
  \includegraphics[width=0.99\linewidth]{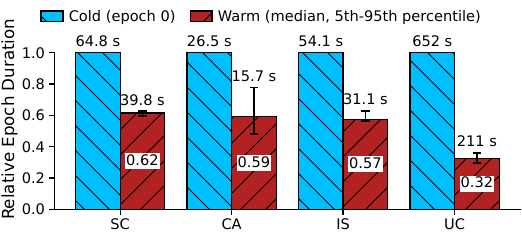}%
    \vspace{-0.25cm}
  \caption{Duration of the first (cold) epoch vs. the median duration of the remaining (warm) epochs per dataset, relative to the cold epoch.}\label{fig:warm-epochs}
\end{figure}

\textbf{Warm-Start Impact:} To measure how much warm-starting the projections speeds up training, Figure~\ref{fig:warm-epochs} compares the first, cold epoch of the full training run with the remaining, warm-started epochs. Warm-starting makes the median epoch about \statWarmStartImpactAvgOthersValue\texttimes{} faster on average on SC, CA, and IS, and \statWarmStartImpactMaxValue\texttimes{} on \statWarmStartImpactMaxDataset{}.

\begin{figure}[!t]
  \centering
  \includegraphics[width=0.99\linewidth]{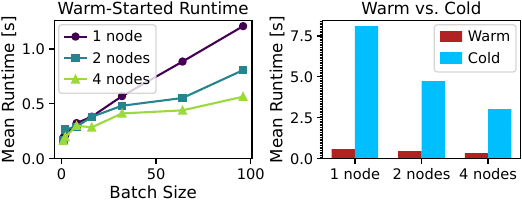}
    \vspace{-0.55cm}
  \caption{Left: Runtimes per batch size and cluster configuration. Right: Mean runtimes over batch sizes w/ and w/o distributed solving or warm starts.}\label{fig:runtime}
\end{figure}

\textbf{Distributed Projection Layer Speedup:} In order to benchmark the impact of distributed computation, we use the large \emph{Workflow Apportionment} dataset, containing \num{10000} instances, from the ML4CO competition \cite{gasse2022ml4co}. It averages \num{4030} variables, \num{4030} constraints, and \num{180300} non-zeros, similar to the IS dataset but with a much harder projection problem due to tight constraints. We run training for 100 epochs for different batch sizes and numbers of workers, with and without warm-starting, and measure the average runtime of the forward passes (Figure~\ref{fig:runtime}). First, starting from batch size 2, distributed solving leads to a considerable speedup, maxing out at \statMaxSpeedupTwoWorkers\texttimes{} for two worker nodes and \statMaxSpeedupFourWorkers\texttimes{} for four. Performance gains slow down with increasing batch sizes, which are subject to GPU memory constraints. Second, averaged over all batch sizes, the speedup of warm-starting ranges from \statSpeedupBatchAvgMin\texttimes{} to \statSpeedupBatchAvgMax\texttimes{}.

\begin{figure}[!t]
  \centering
  \includegraphics[width=0.99\linewidth]{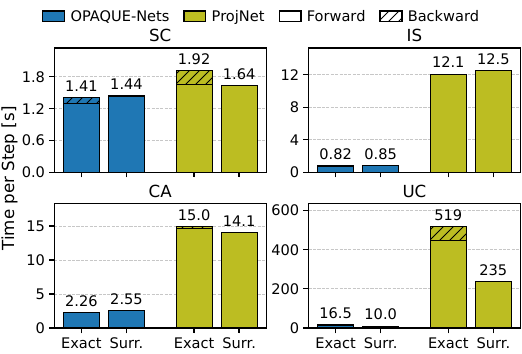}%
    \vspace{-0.25cm}
  \caption{Mean step duration of our polytope projection layer vs. ProjNet's on one batch over 100 epochs, with exact and surrogate gradients.}\label{fig:proj-runtime}
\end{figure}

\textbf{Projection Layer Benchmark:} ProjNet \cite{rashwan2026projnet}, the only other DOL that can solve heterogeneous projection problems like ours, uses the \textit{Component-Averaged Dykstra (CAD) algorithm} (no warm-starting, not \textit{Dijkstra's} algorithm), targets GPU processing, and supports a cheap surrogate gradient on the backward pass. We benchmark whether ProjNet's projection layer, adapted from author-provided code with both its surrogate and exact backward implementation, would serve as a drop-in replacement for our polytope projection layer, in which we implemented their surrogate gradient as well. For each dataset, we train an \solution{} model with each layer and gradient type on the same 60 training instances for 100 epochs with the same initialization, running ProjNet's layer on the GPU and ours on the worker nodes used for training. Both layers stop by OSQP's termination criterion with tolerance $10^{-3}$, without the iteration cap of our training runs. Figure \ref{fig:proj-runtime} shows the mean time per step: our layer is \statProjNetvsOPAQUESC\texttimes{} (SC) to \statProjNetvsOPAQUEUC\texttimes{} (UC) faster than ProjNet with exact gradients. Swapping in ProjNet would stretch our UC training to at least \statProjNetTrainDaysUC{} days (\statProjNetTrainSlowdownUC\texttimes{}). The surrogate gradient makes the backward pass nearly free ($<1\%$ of each step), but it steers the network along a different learning path, changing the forward pass's workload, e.g., \statProjFwdSurrOPAQUENetsUC{} vs. \statProjFwdExactOPAQUENetsUC{} s per pass for our layer on UC. CAD is designed for problems that decompose into many small independent components, and ProjNet's authors leave the handling of difficult problem scaling, which can make CAD stall, for future work \cite{rashwan2026projnet}. However, each of our instances' bipartite representation (Section~\ref{sec:milp}) forms a single connected component, and while the constraint coefficients of SC, IS, and CA are quite uniform, those of UC span over seven orders of magnitude, posing the biggest difficulties for ProjNet.

\subsection{Memory Consumption}

\begin{figure}[!t]
  \centering
  \includegraphics[width=0.99\linewidth]{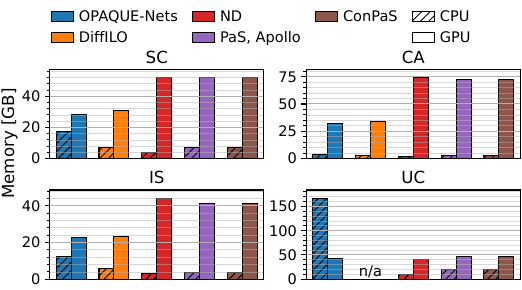}
    \vspace{-0.55cm}
  \caption{CPU and GPU memory peaks for each method on each dataset. Apollo and PaS share the same trained model.}\label{fig:devices-memory}
\end{figure}

Figure \ref{fig:devices-memory} summarizes CPU and GPU memory peaks. As GCP and AMP are used on different datasets, one cannot derive the memory usage from sizes in Table \ref{tab:problem-sizes} alone. For instance, CA, without memory-saving techniques and with the smallest instances, has the highest GPU memory demands.

\textbf{GPU Trends:} DiffILO and \solution{} have lower GPU memory peaks than the supervised methods, mainly because the former's input embedding lengths were tuned to be shorter.%

\textbf{CPU Trends:} CPU memory shows the cost of retaining solver workspaces throughout training. Even though a single node holds all workspaces at once for \solution{}, the available 256\,GB RAM would still suffice. The UC case exhibits an especially large memory spike since we---to maximize runtime performance---used \emph{direct} solving here, which requires saving a symbolic matrix factorization and more for warm-starting \cite{stellato2018osqp}, whereas indirect solving only requires saving a few scalars. Stricter memory limitations could be mitigated by distributing the workspaces across multiple nodes, or switching to indirect solving at the cost of slower runtime.

\begin{figure}[!t]
  \centering
  \includegraphics[width=0.9\linewidth]{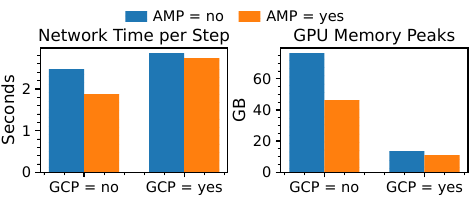}
    \vspace{-0.25cm}
  \caption{Network time and GPU memory for \statSCBenchSteps{} batches of \statSCBenchBatchSize{} SC instances.}\label{fig:memory-tricks}
    \vspace{-0.25cm}
\end{figure}

\textbf{Memory-Saving Techniques:} To evaluate the impact of AMP and GCP on our \solution{} models, we train on SC for \statSCBenchSteps{} steps per configuration with a batch size of \statSCBenchBatchSize{}, the largest that fits into GPU memory without either technique, and measure the peak GPU memory and \textit{network time} (total batch time minus projection time). Figure~\ref{fig:memory-tricks} shows that GCP provides by far the biggest memory savings, reducing the peak by \statGCPPeakReduction\texttimes{} for a moderate runtime cost of \statGCPRuntimeCost{}\,s per step (\statGCPRuntimeCostPct{}\%), as it recomputes activations in the backward pass. AMP alone reduces the peak by \statAMPPeakReduction\texttimes{} and speeds up the network by \statAMPSpeedup\texttimes{}, but has diminishing returns on top of GCP, saving another \statGCPAMPvsGCPPeakReductionPct{}\% of memory (\statGCPAMPPeakReduction\texttimes{} in total). GCP's considerable memory savings enabled larger batches, where the gain in throughput far outweighs the runtime overhead. Since AMP affects numeric precision, we only enabled it on UC, where it was deemed worth it, for all ML methods alike, to keep baselines close to their original implementations.

\section{Related Work}\label{sec:related-work}

\textbf{Prescriptive Analytics:} Prescriptive analytics is an area of \emph{business analytics} for finding the best decision options in a given situation \cite{siksnys2018prescriptive}, most often using \emph{mathematical optimization}, especially MILP, for \emph{automatic} decision making in applied settings \cite{moesmann2025data}. In such pipelines, following a \emph{predict-then-optimize} pattern \cite{elmachtoub2022smart}, data-driven ML is used to parameterize optimization models, e.g., making inventory decisions based on predicted demand \cite{caro2019coordination}, while \solution{}'s role is to \textit{accelerate} evaluation of instantiated PAQs. Existing prescriptive analytics tools exposing interfaces to (M)ILP solvers based on SQL extensions or logic programming, like SolveDB(+) \cite{10.1145/2949689.2949693, 637c08fe03b74483827708ed0c8d6fe5}, the Package Query Language (PaQL) \cite{10.14778/2904483.2904489}, and Tiresias \cite{meliou2012tiresias}, could thus benefit from \solution{}, which is meant to \textit{support} them, not \textit{supplant} them. Package query engines scale evaluation via SketchRefine \cite{10.14778/2904483.2904489,10.1007/s00778-017-0483-4}, which groups similar tuples, i.e., decision variables, offline, solves a sketch ILP over group representatives, and then refines it group by group. This exploits redundancy among interchangeable variables of \textit{one instance} under aggregate constraints, which instances with constraints between specific variables (e.g., UC's ramp limits across individual time steps) lack. \solution{} instead exploits redundancy \textit{across instances}, and could in principle accelerate SketchRefine's recurring ILPs.

\textbf{Learned Query Optimization:} \solution{} is a kind of AI for Databases (AI4DB) \cite{zhou2022database} and complements in-query ML that parameterizes PAQs \cite{moesmann2025data}. Learned optimizers guide or replace relational optimizers, e.g., for join ordering and plan selection \cite{marcus2019neo,yu2020reinforcement,marcus2021bao,yang2022balsa,zhu2023lero}. Classical PQO precomputes a set of plans covering a template's parameter space \cite{ioannidis1992parametric}, while learned PQO selects among cached or generated candidate plans per binding \cite{vaidya2022leveraging,doshi2023kepler,mo2024rankpqo}. As each PAQ plan is centered on a point of the instance's solution space (Algorithm~\ref{alg:s4}), no small candidate set covers the space of plans. \solution{} thus \emph{generates} each plan by predicting its center, like Neo and Balsa \cite{marcus2019neo,yang2022balsa}, but needs no execution feedback, since candidate answers can be scored directly (see Section \ref{sec:unsupervised-training-loss-function}). Learned indexes likewise pair a model's prediction with a local search that guarantees correctness \cite{kraska2018case,ding2020alex}.

\textbf{Learned MILP Heuristics:} \emph{Learned heuristics} using ML for (M)ILP tailor generic solvers to specific problem types \cite{mazyavkina2021reinforcement,bengio2021machine}. In one line of work, ML replaces or enhances components of the tree search in modern (M)ILP solvers, predicting branching directions \cite{gasse2019exact,he2014learning}, extra \emph{cuts} (i.e., constraints) tightening solution estimates \cite{zhang2025learning,baltean2019scoring}, and more \cite{kuang2025accelerate,li2024machine}. In the other, the ML model predicts approximate solutions \emph{end-to-end} \cite{bengio2021machine}, refined by solvers and custom heuristics downstream. \emph{Neural Diving} \cite{nair2020solving} predicts subsets of variables to fix before letting a solver handle the rest, while \emph{Predict-and-Search} and its extensions \cite{han2023gnn,huang2024contrastive,liu2025apollo} restrict the downstream solver to a limited-radius search region. These approaches, all evaluated in our experiments, use \emph{supervised learning}, requiring solver solutions as training data, which can be time-consuming and cause task misalignment. \textit{Reinforcement learning} avoids labels \cite{bello2016neural,nazari2018reinforcement}, but scalability is limited to a few hundred variables \cite{mazyavkina2021reinforcement}, and other \emph{self-supervised} methods are custom-made for specific problems \cite{wang2022unsupervised,wang2023unsupervised}. DiffILO \cite{geng2025differentiable}, the first generic self-supervised end-to-end ML method and one of our baselines, handles constraints \emph{inversely} to ours: \emph{differentiable rounding} (projections) enforces integrality, and a \emph{loss function regularizer} (penalties) polytope feasibility. Still, DiffILO cannot guarantee feasibility or optimality due to its fixed-radius search at inference.

\textbf{Constrained Neural Networks:} Constraining network outputs is ubiquitous in deep learning \cite{prince2023understanding}, either \textit{softly}, by penalizing violations in the loss \cite{nandwani2019primal}, or \textit{hard}, by construction \cite{marquezneila2017imposing,min2024hardnet}. \solution{} combines both, with hard polytope and soft integrality constraints. Integrality can be enforced through \emph{Straight-Through Estimators} \cite{yin2019understanding} or with extra loss terms \cite{ichikawa2024controlling}, of which our own loss term is a special case, but with dynamic pricing instead of a fixed annealing schedule.
More complicated constraints are handled by scaled \emph{penalty terms}, correction steps \cite{dontidc3}, or specialized \emph{projection layers}. Elaborate penalty-based strategies scale penalty multipliers dynamically based on \emph{primal-dual} or \emph{augmented Lagrangian} methods \cite{nandwani2019primal,lee2019deep,huang2021augmented}, widely used due to their generality \cite{kochenderfer2019algorithms}, but learning may stagnate at saddle points \cite{jin2019minmax}.
OptNet \cite{amos2017optnet} and cvxpylayers \cite{agrawal2019differentiable} are principled projection-based approaches that, like our polytope projection layer, use implicit differentiation based on the KKT conditions on the backward pass, but solve dense linear (KKT) systems on the forward pass, which limits scalability \cite{amos2017optnet}. Another DOL uses ADMM on the forward pass and fixed-point-based, implicit differentiation on the backward pass \cite{butler2023efficient}, but does not support general inequality constraints. None of these support \textit{batching heterogeneously-sized problems or distributed solving}. ProjNet \cite{rashwan2026projnet} supports the former, and is thus the most similar method to ours, but our layer is designed around distributed CPU computation, and is significantly faster (see Section \ref{sec:time-results}).
Prior layers specialized in linear constraints \cite{frerix2020homogeneous,wang2023linsatnet,brosowsky2021sample} only enforce $\mat{A}\mat{x} \leq \mat{0}$ for some $\mat{A}$ common to the entire dataset \cite{frerix2020homogeneous}, restrict constraint coefficients \cite{wang2023linsatnet}, or require all sample polytopes' vertices upfront \cite{brosowsky2021sample}.

\section{Conclusion}
\label{sec:conclusion-and-future-work}

We introduced PAQs, declarative optimization query templates whose recurring instantiations form parametric MILP workloads, and \solution{}, a learned optimizer that gives each new instance a plan for the solver. \solution{} addresses the three challenges of Section \ref{sec:introduction}: it avoids approximate \textit{label dependence} by self-supervised training, even beating the 1-hour collection solves on \statISvsCollectCount{} IS and \statCAvsCollectCount{} CA instances (C1); it preserves \textit{correctness}, as projection guarantees that model outputs satisfy the linear constraints and iterative search eventually finds the optimum (C2); and it \textit{scales} to instances over an order of magnitude larger than previously demonstrated for ML baselines by turning projection into an incremental, distributed computation, being the only ML method to beat Gurobi at that scale (C3). In our experiments, \solution{} found feasible solutions on all test instances, with a $\sim$\statPIvsGRBApproxMin{}\texttimes{} to $\sim$\statPIvsGRBApproxMax{}\texttimes{} smaller optimality gap over time than Gurobi. Despite solving many quadratic programs, it trains in time comparable to supervised ML baselines, without their label collection, and within the resources of a single node.
Future work includes (1) integrating \solution{} into the optimizer of systems such as SolveDB+, (2) more efficient learning representations for larger datasets, and (3) holistic incremental computation for similar but changing variables and constraints.

\section*{AI-Generated Content Acknowledgment}
Claude Opus 5.5 (Anthropic) supported the writing process by proofreading and suggesting edits to author drafts of the manuscript, specifically to improve sentence-level clarity and conciseness as well as consistency of nomenclature. Claude also generated the Python code used to produce all figures, tables, and inline macros for results reporting in Section \ref{sec:experiments}. All experiments, analyses, and conclusions are the authors’ own. The authors verified all AI-generated content and are solely responsible for the final manuscript, including any errors.

\IEEEtriggercmd{\balance}\IEEEtriggeratref{96} %
\bibliographystyle{IEEEtran}
\bibliography{references.bib}

\begin{thebibliography}{100}
\providecommand{\url}[1]{#1}
\csname url@samestyle\endcsname
\providecommand{\newblock}{\relax}
\providecommand{\bibinfo}[2]{#2}
\providecommand{\BIBentrySTDinterwordspacing}{\spaceskip=0pt\relax}
\providecommand{\BIBentryALTinterwordstretchfactor}{4}
\providecommand{\BIBentryALTinterwordspacing}{\spaceskip=\fontdimen2\font plus
\BIBentryALTinterwordstretchfactor\fontdimen3\font minus
  \fontdimen4\font\relax}
\providecommand{\BIBforeignlanguage}[2]{{%
\expandafter\ifx\csname l@#1\endcsname\relax
\typeout{** WARNING: IEEEtran.bst: No hyphenation pattern has been}%
\typeout{** loaded for the language `#1'. Using the pattern for}%
\typeout{** the default language instead.}%
\else
\language=\csname l@#1\endcsname
\fi
#2}}
\providecommand{\BIBdecl}{\relax}
\BIBdecl

\bibitem{CohenDDHW09}
J.~Cohen \emph{et~al.}, ``{MAD Skills: New Analysis Practices for Big Data},''
  \emph{{PVLDB}}, vol.~2, no.~2, 2009.

\bibitem{Haas2011DataDead}
P.~J. Haas, P.~P. Maglio, P.~G. Selinger, and W.-C. Tan, ``Data is dead...
  without what-if models,'' \emph{Proceedings of the VLDB Endowment (PVLDB)},
  vol.~4, no.~12, pp. 1486--1489, 2011.

\bibitem{lustig2010analytics}
\BIBentryALTinterwordspacing
I.~Lustig, B.~Dietrich, C.~Johnson, and C.~Dziekan, ``The analytics journey: an
  {IBM} view of the structured data analysis landscape: descriptive, predictive
  and prescriptive analytics,'' \emph{Analytics Magazine}, pp. 11--18, 2010.
  [Online]. Available:
  \url{https://pubsonline.informs.org/do/10.1287/LYTX.2010.06.01/abs/}
\BIBentrySTDinterwordspacing

\bibitem{frazzetto2019prescriptive}
\BIBentryALTinterwordspacing
D.~Frazzetto, T.~D. Nielsen, T.~B. Pedersen, and L.~{\v{S}}ik{\v{s}}nys,
  ``Prescriptive analytics: a survey of emerging trends and technologies,''
  \emph{The VLDB Journal}, vol.~28, no.~4, pp. 575--595, 2019. [Online].
  Available: \url{https://doi.org/10.1007/s00778-019-00539-y}
\BIBentrySTDinterwordspacing

\bibitem{goyal2016asset}
\BIBentryALTinterwordspacing
A.~Goyal, E.~Aprilia, G.~Janssen, Y.~Kim, T.~Kumar, R.~Mueller, D.~Phan,
  A.~Raman, J.~Schuddebeurs, J.~Xiong \emph{et~al.}, ``Asset health management
  using predictive and prescriptive analytics for the electric power grid,''
  \emph{IBM Journal of Research and Development}, vol.~60, no.~1, pp. 4--1,
  2016. [Online]. Available: \url{https://doi.org/10.1147/JRD.2015.2475935}
\BIBentrySTDinterwordspacing

\bibitem{ravi2021optimizing}
\BIBentryALTinterwordspacing
V.~Ravi and V.~Madhav, ``Optimizing the reliability of a bank with logistic
  regression and particle swarm optimization,'' in \emph{Data Management,
  Analytics and Innovation: Proceedings of ICDMAI 2021, Volume 1}.\hskip 1em
  plus 0.5em minus 0.4em\relax Springer, 2021, pp. 91--107. [Online].
  Available: \url{https://doi.org/10.1007/978-981-16-2934-1_6}
\BIBentrySTDinterwordspacing

\bibitem{shi2023operations}
\BIBentryALTinterwordspacing
P.~Shi, J.~E. Helm, C.~Chen, J.~Lim, R.~P. Parker, T.~Tinsley, and J.~Cecil,
  ``Operations (management) warp speed: Rapid deployment of hospital-focused
  predictive/prescriptive analytics for the {COVID}-19 pandemic,''
  \emph{Production and Operations Management}, vol.~32, no.~5, pp. 1433--1452,
  2023. [Online]. Available: \url{https://doi.org/10.1111/poms.13648}
\BIBentrySTDinterwordspacing

\bibitem{oudani2023prescriptive}
\BIBentryALTinterwordspacing
M.~Oudani, A.~Sebbar, K.~Zkik, and A.~Belhadi, ``A prescriptive analytics
  approach for port logistics planning,'' in \emph{2023 9th International
  Conference on Control, Decision and Information Technologies (CoDIT)}.\hskip
  1em plus 0.5em minus 0.4em\relax IEEE, 2023, pp. 77--81. [Online]. Available:
  \url{https://doi.org/10.1109/CoDIT58514.2023.10284173}
\BIBentrySTDinterwordspacing

\bibitem{karakaya2024sensor}
\BIBentryALTinterwordspacing
{\c{S}}.~Karakaya, M.~Yildirim, N.~Gebraeel, and T.~Xia, ``A sensor-driven
  operations and maintenance planning approach for large-scale leased
  manufacturing systems,'' \emph{International Journal of Production Research},
  vol.~62, no.~24, pp. 8701--8718, 2024. [Online]. Available:
  \url{https://doi.org/10.1080/00207543.2024.2347564}
\BIBentrySTDinterwordspacing

\bibitem{ceselli2019optimized}
\BIBentryALTinterwordspacing
A.~Ceselli, M.~Fiore, M.~Premoli, and S.~Secci, ``Optimized assignment patterns
  in mobile edge cloud networks,'' \emph{Computers \& Operations Research},
  vol. 106, pp. 246--259, 2019. [Online]. Available:
  \url{https://doi.org/10.1016/j.cor.2018.02.022}
\BIBentrySTDinterwordspacing

\bibitem{Meliou2025DataManagement}
A.~Meliou and A.~Abouzeid, ``Data management perspectives on prescriptive
  analytics,'' in \emph{ICDT}, 2025, invited Talk.

\bibitem{10.1145/2949689.2949693}
L.~\v{S}ik\v{s}nys and T.~B. Pedersen, ``{SolveDB}: Integrating optimization
  problem solvers into {SQL} databases,'' in \emph{SSDBM}, 2016.

\bibitem{637c08fe03b74483827708ed0c8d6fe5}
L.~Siksnys, T.~B. Pedersen, T.~D. Nielsen, and D.~Frazzetto, ``{SolveDB+}:
  {SQL}-based prescriptive analytics,'' in \emph{EDBT}.\hskip 1em plus 0.5em
  minus 0.4em\relax OpenProceedings, 2021, pp. 133--144.

\bibitem{10.14778/2904483.2904489}
M.~Brucato, J.~F. Beltran, A.~Abouzied, and A.~Meliou, ``Scalable package
  queries in relational database systems,'' \emph{Proc. VLDB Endow.}, vol.~9,
  no.~7, p. 576–587, 2016.

\bibitem{10.1007/s00778-017-0483-4}
M.~Brucato, A.~Abouzied, and A.~Meliou, ``Package queries: efficient and
  scalable computation of high-order constraints,'' \emph{The VLDB Journal},
  vol.~27, no.~5, p. 693–718, 2018.

\bibitem{10.1145/3093754.3093761}
------, ``A scalable execution engine for package queries,'' \emph{SIGMOD
  Rec.}, vol.~46, no.~1, p. 24–31, 2017.

\bibitem{gurobi}
\BIBentryALTinterwordspacing
{Gurobi Optimization, LLC}, ``{Gurobi Optimizer Reference Manual},'' 2026.
  [Online]. Available: \url{https://www.gurobi.com}
\BIBentrySTDinterwordspacing

\bibitem{cplex2009v12}
\emph{V12.1: User's Manual for {CPLEX}}, International Business Machines
  Corporation, 2009.

\bibitem{padhy2004unit}
\BIBentryALTinterwordspacing
N.~P. Padhy, ``Unit commitment - a bibliographical survey,'' \emph{IEEE
  Transactions on power systems}, vol.~19, no.~2, pp. 1196--1205, 2004.
  [Online]. Available: \url{https://doi.org/10.1109/TPWRS.2003.821611}
\BIBentrySTDinterwordspacing

\bibitem{ioannidis1992parametric}
\BIBentryALTinterwordspacing
Y.~E. Ioannidis, R.~T. Ng, K.~Shim, and T.~K. Sellis, ``Parametric query
  optimization,'' in \emph{Proceedings of the 18th International Conference on
  Very Large Data Bases (VLDB)}, 1992, pp. 103--114. [Online]. Available:
  \url{https://www.vldb.org/conf/1992/P103.PDF}
\BIBentrySTDinterwordspacing

\bibitem{vaidya2022leveraging}
K.~Vaidya, A.~Dutt, V.~Narasayya, and S.~Chaudhuri, ``Leveraging query logs and
  machine learning for parametric query optimization,'' \emph{Proceedings of
  the VLDB Endowment}, vol.~15, no.~3, pp. 401--413, 2022.

\bibitem{doshi2023kepler}
L.~Doshi, V.~Zhuang, G.~Jain, R.~Marcus, H.~Huang, D.~Alt{\i}nb{\"u}ken,
  E.~Brevdo, and C.~Fraser, ``{Kepler}: Robust learning for parametric query
  optimization,'' \emph{Proceedings of the ACM on Management of Data}, vol.~1,
  no.~1, pp. 109:1--109:25, 2023.

\bibitem{mo2024rankpqo}
S.~Mo, Y.~Zhao, Z.~Bao, Q.~Xu, C.~Yang, and G.~Cong, ``{RankPQO}:
  Learning-to-rank for parametric query optimization,'' \emph{Proceedings of
  the VLDB Endowment}, vol.~18, no.~3, pp. 863--875, 2024.

\bibitem{marcus2019neo}
R.~Marcus, P.~Negi, H.~Mao, C.~Zhang, M.~Alizadeh, T.~Kraska, O.~Papaemmanouil,
  and N.~Tatbul, ``{Neo}: A learned query optimizer,'' \emph{Proceedings of the
  VLDB Endowment}, vol.~12, no.~11, pp. 1705--1718, 2019.

\bibitem{yang2022balsa}
Z.~Yang, W.-L. Chiang, S.~Luan, G.~Mittal, M.~Luo, and I.~Stoica, ``{Balsa}:
  Learning a query optimizer without expert demonstrations,'' in
  \emph{Proceedings of the 2022 International Conference on Management of Data
  (SIGMOD)}.\hskip 1em plus 0.5em minus 0.4em\relax ACM, 2022, pp. 931--944.

\bibitem{zhu2023lero}
R.~Zhu, W.~Chen, B.~Ding, X.~Chen, A.~Pfadler, Z.~Wu, and J.~Zhou, ``{Lero}: A
  learning-to-rank query optimizer,'' \emph{Proceedings of the VLDB Endowment},
  vol.~16, no.~6, pp. 1466--1479, 2023.

\bibitem{kotary2021end}
J.~Kotary, F.~Fioretto, P.~Van~Hentenryck, and B.~Wilder, ``End-to-end
  constrained optimization learning: A survey,'' in \emph{Proceedings of the
  Thirtieth International Joint Conference on Artificial Intelligence
  ({IJCAI})}.\hskip 1em plus 0.5em minus 0.4em\relax International Joint
  Conferences on Artificial Intelligence Organization, 2021, pp. 4475--4482,
  survey Track.

\bibitem{dontidc3}
\BIBentryALTinterwordspacing
P.~L. Donti, D.~Rolnick, and J.~Z. Kolter, ``{DC3}: A learning method for
  optimization with hard constraints,'' in \emph{International Conference on
  Learning Representations}, 2021. [Online]. Available:
  \url{https://openreview.net/forum?id=V1ZHVxJ6dSS}
\BIBentrySTDinterwordspacing

\bibitem{bengio2021machine}
\BIBentryALTinterwordspacing
Y.~Bengio, A.~Lodi, and A.~Prouvost, ``Machine learning for combinatorial
  optimization: a methodological tour d’horizon,'' \emph{European Journal of
  Operational Research}, vol. 290, no.~2, pp. 405--421, 2021. [Online].
  Available:
  \url{https://www.sciencedirect.com/science/article/pii/S0377221720306895}
\BIBentrySTDinterwordspacing

\bibitem{nair2020solving}
\BIBentryALTinterwordspacing
V.~Nair, S.~Bartunov, F.~Gimeno, I.~Von~Glehn, P.~Lichocki, I.~Lobov,
  B.~O'Donoghue, N.~Sonnerat, C.~Tjandraatmadja, P.~Wang \emph{et~al.},
  ``Solving mixed integer programs using neural networks,'' \emph{arXiv
  preprint}, 2020. [Online]. Available:
  \url{https://doi.org/10.48550/arXiv.2012.13349}
\BIBentrySTDinterwordspacing

\bibitem{han2023gnn}
\BIBentryALTinterwordspacing
Q.~Han, L.~Yang, Q.~Chen, X.~Zhou, D.~Zhang, A.~Wang, R.~Sun, and X.~Luo, ``A
  {GNN}-guided predict-and-search framework for mixed-integer linear
  programming,'' in \emph{ICLR}, 2023. [Online]. Available:
  \url{https://doi.org/10.48550/arXiv.2302.05636}
\BIBentrySTDinterwordspacing

\bibitem{huang2024contrastive}
\BIBentryALTinterwordspacing
T.~Huang, A.~M. Ferber, A.~Zharmagambetov, Y.~Tian, and B.~Dilkina,
  ``Contrastive predict-and-search for mixed integer linear programs,'' in
  \emph{Forty-first International Conference on Machine Learning}, 2024.
  [Online]. Available: \url{https://proceedings.mlr.press/v235/huang24f.html}
\BIBentrySTDinterwordspacing

\bibitem{liu2025apollo}
\BIBentryALTinterwordspacing
H.~Liu, J.~Wang, Z.~Geng, X.~Li, Y.~Zong, F.~Zhu, J.~Hao, and F.~Wu,
  ``{Apollo-MILP}: An alternating prediction-correction neural solving
  framework for mixed-integer linear programming,'' in \emph{International
  Conference on Learning Representations}, vol. 2025, 2025, pp.
  94\,513--94\,540. [Online]. Available: \url{https://arxiv.org/abs/2503.01129}
\BIBentrySTDinterwordspacing

\bibitem{geng2025differentiable}
\BIBentryALTinterwordspacing
Z.~Geng, J.~Wang, X.~Li, F.~Zhu, J.~Hao, B.~Li, and F.~Wu, ``Differentiable
  integer linear programming,'' in \emph{The Thirteenth International
  Conference on Learning Representations}, 2025. [Online]. Available:
  \url{https://openreview.net/forum?id=FPfCUJTsCn}
\BIBentrySTDinterwordspacing

\bibitem{kochenderfer2019algorithms}
M.~J. Kochenderfer and T.~A. Wheeler, \emph{Algorithms for optimization}.\hskip
  1em plus 0.5em minus 0.4em\relax MIT Press, 2019.

\bibitem{tang2024learning}
\BIBentryALTinterwordspacing
B.~Tang, E.~B. Khalil, and J.~Drgo{\v{n}}a, ``Learning to optimize for
  mixed-integer non-linear programming with feasibility guarantees,''
  \emph{arXiv preprint}, 2024. [Online]. Available:
  \url{https://doi.org/10.48550/arXiv.2410.11061}
\BIBentrySTDinterwordspacing

\bibitem{gasse2019exact}
\BIBentryALTinterwordspacing
M.~Gasse, D.~Ch{\'e}telat, N.~Ferroni, L.~Charlin, and A.~Lodi, ``Exact
  combinatorial optimization with graph convolutional neural networks,'' in
  \emph{Advances in Neural Information Processing Systems}, vol.~32, 2019.
  [Online]. Available:
  \url{https://proceedings.neurips.cc/paper_files/paper/2019/hash/d14c2267d848abeb81fd590f371d39bd-Abstract.html}
\BIBentrySTDinterwordspacing

\bibitem{wu2020comprehensive}
\BIBentryALTinterwordspacing
Z.~Wu, S.~Pan, F.~Chen, G.~Long, C.~Zhang, and P.~S. Yu, ``A comprehensive
  survey on graph neural networks,'' \emph{IEEE transactions on neural networks
  and learning systems}, vol.~32, no.~1, pp. 4--24, 2020. [Online]. Available:
  \url{https://doi.org/10.1109/TNNLS.2020.2978386}
\BIBentrySTDinterwordspacing

\bibitem{andrychowicz2016learning}
\BIBentryALTinterwordspacing
M.~Andrychowicz, M.~Denil, S.~Gomez, M.~W. Hoffman, D.~Pfau, T.~Schaul,
  B.~Shillingford, and N.~De~Freitas, ``Learning to learn by gradient descent
  by gradient descent,'' in \emph{Advances in Neural Information Processing
  Systems}, vol.~29, 2016. [Online]. Available:
  \url{https://proceedings.neurips.cc/paper/2016/hash/fb87582825f9d28a8d42c5e5e5e8b23d-Abstract.html}
\BIBentrySTDinterwordspacing

\bibitem{geng2021training}
\BIBentryALTinterwordspacing
Z.~Geng, X.-Y. Zhang, S.~Bai, Y.~Wang, and Z.~Lin, ``On training implicit
  models,'' in \emph{Advances in Neural Information Processing Systems},
  vol.~34, 2021, pp. 24\,247--24\,260. [Online]. Available:
  \url{https://proceedings.neurips.cc/paper_files/paper/2021/hash/cb8da6767461f2812ae4290eac7cbc42-Abstract.html}
\BIBentrySTDinterwordspacing

\bibitem{amos2017optnet}
\BIBentryALTinterwordspacing
B.~Amos and J.~Z. Kolter, ``{OptNet}: Differentiable optimization as a layer in
  neural networks,'' in \emph{International conference on machine
  learning}.\hskip 1em plus 0.5em minus 0.4em\relax PMLR, 2017, pp. 136--145.
  [Online]. Available:
  \url{https://proceedings.mlr.press/v70/amos17a/amos17a.pdf}
\BIBentrySTDinterwordspacing

\bibitem{karush1939minima}
W.~Karush, ``Minima of functions of several variables with inequalities as side
  constraints,'' \emph{M. Sc. Dissertation. Dept. of Mathematics, Univ. of
  Chicago}, 1939.

\bibitem{kuhn2013nonlinear}
H.~W. Kuhn and A.~W. Tucker, ``Nonlinear programming,'' in \emph{Traces and
  emergence of nonlinear programming}.\hskip 1em plus 0.5em minus 0.4em\relax
  Springer, 2013, pp. 247--258.

\bibitem{kolter2020deepimplicit}
Z.~Kolter, D.~Duvenaud, and M.~Johnson, ``Deep implicit layers: Neural {ODEs},
  deep equilibrium models, and beyond,'' NeurIPS 2020 Tutorial Companion
  Website, 2020, \url{https://implicit-layers-tutorial.org/}.

\bibitem{krantz2002implicit}
S.~G. Krantz and H.~R. Parks, \emph{The implicit function theorem: history,
  theory, and applications}.\hskip 1em plus 0.5em minus 0.4em\relax Springer,
  2002, vol. 202, no.~11.

\bibitem{butler2023efficient}
\BIBentryALTinterwordspacing
A.~Butler and R.~H. Kwon, ``Efficient differentiable quadratic programming
  layers: an {ADMM} approach,'' \emph{Computational Optimization and
  Applications}, vol.~84, no.~2, pp. 449--476, 2023. [Online]. Available:
  \url{https://doi.org/10.1007/s10589-022-00422-7}
\BIBentrySTDinterwordspacing

\bibitem{wang2026milpnet}
\BIBentryALTinterwordspacing
R.~Wang, X.~Li, and M.~Wang, ``{MILPnet}: A multi-scale architecture with
  geometric feature sequence representations for advancing milp problems,'' in
  \emph{International Conference on Learning Representations}, vol. 2026, 2026,
  pp. 112\,771--112\,808. [Online]. Available:
  \url{https://proceedings.iclr.cc/paper_files/paper/2026/file/b75ce884441c983f7357a312ffa02a3c-Paper-Conference.pdf}
\BIBentrySTDinterwordspacing

\bibitem{huang2026general}
P.~Huang, Y.~Wu, Y.~Ma, C.~Wu, W.~Zhang, and W.~Song, ``A general neural
  backbone for mixed-integer linear optimization via dual attention,''
  \emph{arXiv preprint arXiv:2601.04509}, 2026.

\bibitem{maddison2017concrete}
\BIBentryALTinterwordspacing
C.~J. Maddison, A.~Mnih, and Y.~W. Teh, ``The {Concrete} distribution: A
  continuous relaxation of discrete random variables,'' in \emph{International
  Conference on Learning Representations}, 2017. [Online]. Available:
  \url{https://openreview.net/forum?id=S1jE5L5gl}
\BIBentrySTDinterwordspacing

\bibitem{ichikawa2024controlling}
\BIBentryALTinterwordspacing
Y.~Ichikawa, ``Controlling continuous relaxation for combinatorial
  optimization,'' in \emph{Advances in Neural Information Processing Systems},
  vol.~37, 2024, pp. 47\,189--47\,216. [Online]. Available:
  \url{https://proceedings.neurips.cc/paper_files/paper/2024/hash/54191f424e9013fc1d7b923f6e45dff4-Abstract-Conference.html}
\BIBentrySTDinterwordspacing

\bibitem{raghavachari1969connections}
M.~Raghavachari, ``On connections between zero-one integer programming and
  concave programming under linear constraints,'' \emph{Operations Research},
  vol.~17, no.~4, pp. 680--684, 1969.

\bibitem{kalantari1982penalty}
B.~Kalantari and J.~B. Rosen, ``Penalty for zero--one integer equivalent
  problem,'' \emph{Mathematical Programming}, vol.~24, pp. 229--232, 1982.

\bibitem{haarnoja2018soft}
\BIBentryALTinterwordspacing
T.~Haarnoja, A.~Zhou, K.~Hartikainen, G.~Tucker, S.~Ha, J.~Tan, V.~Kumar,
  H.~Zhu, A.~Gupta, P.~Abbeel \emph{et~al.}, ``Soft actor-critic algorithms and
  applications,'' \emph{arXiv preprint}, 2018. [Online]. Available:
  \url{https://doi.org/10.48550/arXiv.1812.05905}
\BIBentrySTDinterwordspacing

\bibitem{fioretto2021lagrangian}
F.~Fioretto, P.~Van~Hentenryck, T.~W.~K. Mak, C.~Tran, F.~Baldo, and
  M.~Lombardi, ``{Lagrangian} duality for constrained deep learning,'' in
  \emph{Machine Learning and Knowledge Discovery in Databases ({ECML PKDD}
  2020)}, ser. Lecture Notes in Computer Science.\hskip 1em plus 0.5em minus
  0.4em\relax Springer, 2021, pp. 118--135.

\bibitem{bello2016neural}
I.~Bello, H.~Pham, Q.~V. Le, M.~Norouzi, and S.~Bengio, ``Neural combinatorial
  optimization with reinforcement learning,'' \emph{arXiv preprint
  arXiv:1611.09940}, 2016.

\bibitem{fischetti2003local}
\BIBentryALTinterwordspacing
M.~Fischetti and A.~Lodi, ``Local branching,'' \emph{Mathematical programming},
  vol.~98, no.~1, pp. 23--47, 2003. [Online]. Available:
  \url{https://doi.org/10.1007/s10107-003-0395-5}
\BIBentrySTDinterwordspacing

\bibitem{chinneck2008feasibility}
J.~W. Chinneck, \emph{Feasibility and Infeasibility in Optimization: Algorithms
  and Computational Methods}, ser. International Series in Operations Research
  \& Management Science.\hskip 1em plus 0.5em minus 0.4em\relax New York, NY:
  Springer, 2008, vol. 118.

\bibitem{chinneck1991locating}
J.~W. Chinneck and E.~W. Dravnieks, ``Locating minimal infeasible constraint
  sets in linear programs,'' \emph{ORSA Journal on Computing}, vol.~3, no.~2,
  pp. 157--168, 1991.

\bibitem{guieu1999analyzing}
O.~Guieu and J.~W. Chinneck, ``Analyzing infeasible mixed-integer and integer
  linear programs,'' \emph{INFORMS Journal on Computing}, vol.~11, no.~1, pp.
  63--77, 1999.

\bibitem{angelelli2010kernel}
E.~Angelelli, R.~Mansini, and M.~G. Speranza, ``Kernel search: A general
  heuristic for the multi-dimensional knapsack problem,'' \emph{Computers \&
  Operations Research}, vol.~37, no.~11, pp. 2017--2026, 2010.

\bibitem{fischetti2010heuristics}
M.~Fischetti, A.~Lodi \emph{et~al.}, ``Heuristics in mixed integer
  programming,'' \emph{Wiley Encyclopedia of Operations Research and Management
  Science. John Wiley \& Sons, Inc}, pp. 2--23, 2010.

\bibitem{beck2017first}
\BIBentryALTinterwordspacing
A.~Beck, \emph{First-order methods in optimization}.\hskip 1em plus 0.5em minus
  0.4em\relax SIAM, 2017. [Online]. Available:
  \url{https://epubs.siam.org/doi/book/10.1137/1.9781611974997}
\BIBentrySTDinterwordspacing

\bibitem{huang2025restarted}
Y.~Huang, W.~Zhang, H.~Li, D.~Ge, H.~Liu, and Y.~Ye, ``A restarted primal-dual
  hybrid conjugate gradient method for large-scale quadratic programming,''
  \emph{INFORMS Journal on Computing}, 2025.

\bibitem{applegate2021practical}
\BIBentryALTinterwordspacing
D.~Applegate, M.~D{\'\i}az, O.~Hinder, H.~Lu, M.~Lubin, B.~O'Donoghue, and
  W.~Schudy, ``Practical large-scale linear programming using primal-dual
  hybrid gradient,'' in \emph{Advances in Neural Information Processing
  Systems}, vol.~34, 2021, pp. 20\,243--20\,257. [Online]. Available:
  \url{https://proceedings.neurips.cc/paper/2021/hash/a8fbbd3b11424ce032ba813493d95ad7-Abstract.html}
\BIBentrySTDinterwordspacing

\bibitem{stellato2018osqp}
B.~Stellato, G.~Banjac, P.~Goulart, A.~Bemporad, and S.~Boyd, ``{OSQP}: An
  operator splitting solver for quadratic programs,'' \emph{Mathematical
  Programming Computation}, vol.~12, no.~4, pp. 637--672, 2020.

\bibitem{glowinski2014alternating}
R.~Glowinski, ``On alternating direction methods of multipliers: a historical
  perspective,'' \emph{Modeling, simulation and optimization for science and
  technology}, pp. 59--82, 2014.

\bibitem{osqp-gpu}
\BIBentryALTinterwordspacing
M.~Schubiger, G.~Banjac, and J.~Lygeros, ``{GPU} acceleration of {ADMM} for
  large-scale quadratic programming,'' \emph{Journal of Parallel and
  Distributed Computing}, vol. 144, pp. 55--67, 2020. [Online]. Available:
  \url{https://doi.org/10.1016/j.jpdc.2020.05.021}
\BIBentrySTDinterwordspacing

\bibitem{hintjens2011omq}
P.~Hintjens \emph{et~al.}, ``{{\O}MQ} - the guide,''
  \url{https://zguide.zeromq.org/}, accessed: 2026-04-13.

\bibitem{prince2023understanding}
S.~J. Prince, \emph{Understanding deep learning}.\hskip 1em plus 0.5em minus
  0.4em\relax MIT press, 2023.

\bibitem{balinski2010fair}
M.~L. Balinski and H.~P. Young, \emph{Fair representation: meeting the ideal of
  one man, one vote}.\hskip 1em plus 0.5em minus 0.4em\relax Rowman \&
  Littlefield, 2010.

\bibitem{paige1975solution}
\BIBentryALTinterwordspacing
C.~C. Paige and M.~A. Saunders, ``Solution of sparse indefinite systems of
  linear equations,'' \emph{SIAM journal on numerical analysis}, vol.~12,
  no.~4, pp. 617--629, 1975. [Online]. Available:
  \url{https://doi.org/10.1137/0712047}
\BIBentrySTDinterwordspacing

\bibitem{prouvost2020ecole}
\BIBentryALTinterwordspacing
A.~Prouvost, J.~Dumouchelle, L.~Scavuzzo, M.~Gasse, D.~Ch{\'e}telat, and
  A.~Lodi, ``Ecole: A gym-like library for machine learning in combinatorial
  optimization solvers,'' \emph{arXiv preprint}, 2020. [Online]. Available:
  \url{https://doi.org/10.48550/arXiv.2011.06069}
\BIBentrySTDinterwordspacing

\bibitem{ye2025milpbench}
\BIBentryALTinterwordspacing
H.~Ye, Y.~Cheng, H.~Xu, Z.~Cao, and H.~Qin, ``{MILPBench}: A large-scale
  benchmark test suite for mixed integer linear programming problems,'' in
  \emph{Proceedings of the Genetic and Evolutionary Computation Conference},
  2025, pp. 94--103. [Online]. Available:
  \url{https://doi.org/10.1145/3712256.3726324}
\BIBentrySTDinterwordspacing

\bibitem{brown2018pypsa}
T.~Brown, J.~H{\"o}rsch, and D.~Schlachtberger, ``{PyPSA}: Python for power
  system analysis,'' \emph{Journal of Open Research Software}, vol.~6, no.~1,
  p.~4, 2018.

\bibitem{horsch2018pypsaeur}
J.~H{\"o}rsch, F.~Hofmann, D.~Schlachtberger, and T.~Brown, ``{PyPSA-Eur}: An
  open optimisation model of the {European} transmission system,'' \emph{Energy
  Strategy Reviews}, vol.~22, pp. 207--215, 2018.

\bibitem{eu2017sogl}
\BIBentryALTinterwordspacing
{European Commission}, ``Commission regulation ({EU}) 2017/1485 of 2 august
  2017 establishing a guideline on electricity transmission system operation,''
  Official Journal of the European Union, L 220, 25.8.2017, pp.~1--120, 2017.
  [Online]. Available: \url{http://data.europa.eu/eli/reg/2017/1485/oj}
\BIBentrySTDinterwordspacing

\bibitem{gnnpas_code}
Q.~Han, L.~Yang, Q.~Chen, X.~Zhou, D.~Zhang, A.~Wang, R.~Sun, and X.~Luo,
  ``Predict-and-search\_milp\_method: Code for {GNN}-guided predict-and-search
  framework,'' \url{https://github.com/sribdcn/Predict-and-Search_MILP_method},
  2023, accessed: 2026-04-10.

\bibitem{l2odiffilo_code}
{MIRALab-USTC}, ``L2o-diffilo: Code for "differentiable integer linear
  programming",'' \url{https://github.com/MIRALab-USTC/L2O-DiffILO}, 2025,
  accessed: 2026-04-10.

\bibitem{milpbench_code}
H.~Ye, Y.~Cheng, H.~Xu, Z.~Cao, and H.~Qin, ``{MILPBench}: Large-scale
  benchmark test suite for mixed integer linear programming (code and
  dataset),'' \url{https://github.com/thuiar/MILPBench}, 2025, accessed:
  2026-04-10.

\bibitem{milpx_code}
{happypu326}, ``{MILP-X}: A machine learning framework for mixed integer linear
  programming,'' \url{https://github.com/happypu326/MILP-X}, 2026, accessed:
  2026-10-13.

\bibitem{neal2011distributed}
\BIBentryALTinterwordspacing
P.~Neal, C.~Eric, P.~Borja, and E.~Jonathan, ``Distributed optimization and
  statistical learning via the alternating direction method of multipliers,''
  \emph{Foundations and Trends{\textregistered} in Machine learning}, vol.~3,
  no.~1, pp. 1--122, 2011. [Online]. Available:
  \url{https://doi.org/10.1561/2200000016}
\BIBentrySTDinterwordspacing

\bibitem{berthold2013measuring}
T.~Berthold, ``Measuring the impact of primal heuristics,'' \emph{Operations
  research letters}, vol.~41, no.~6, pp. 611--614, 2013.

\bibitem{rocklin2015dask}
\BIBentryALTinterwordspacing
M.~Rocklin \emph{et~al.}, ``Dask: Parallel computation with blocked algorithms
  and task scheduling.'' in \emph{SciPy}, 2015, pp. 126--132. [Online].
  Available: \url{https://doi.org/10.25080/MAJORA-7B98E3ED-013}
\BIBentrySTDinterwordspacing

\bibitem{shaw1998using}
P.~Shaw, ``Using constraint programming and local search methods to solve
  vehicle routing problems,'' in \emph{Principles and Practice of Constraint
  Programming --- CP98}, M.~Maher and J.-F. Puget, Eds.\hskip 1em plus 0.5em
  minus 0.4em\relax Berlin, Heidelberg: Springer Berlin Heidelberg, 1998, pp.
  417--431.

\bibitem{danna2005exploring}
E.~Danna, E.~Rothberg, and C.~L. Pape, ``Exploring relaxation induced
  neighborhoods to improve mip solutions,'' \emph{Mathematical Programming},
  vol. 102, no.~1, pp. 71--90, 2005.

\bibitem{hirth2018entsoe}
\BIBentryALTinterwordspacing
L.~Hirth, J.~M{\"{u}}hlenpfordt, and M.~Bulkeley, ``The entso-e transparency
  platform -- a review of europe's most ambitious electricity data platform,''
  \emph{Applied Energy}, vol. 225, pp. 1054--1067, 2018. [Online]. Available:
  \url{https://ideas.repec.org/a/eee/appene/v225y2018icp1054-1067.html}
\BIBentrySTDinterwordspacing

\bibitem{gasse2022ml4co}
\BIBentryALTinterwordspacing
M.~Gasse \emph{et~al.}, ``The machine learning for combinatorial optimization
  competition ({ML4CO}): Results and insights,'' in \emph{Proceedings of the
  NeurIPS 2021 Competitions and Demonstrations Track}, ser. Proceedings of
  Machine Learning Research, vol. 176.\hskip 1em plus 0.5em minus 0.4em\relax
  PMLR, 2022, pp. 220--231. [Online]. Available:
  \url{https://proceedings.mlr.press/v176/gasse22a.html}
\BIBentrySTDinterwordspacing

\bibitem{rashwan2026projnet}
\BIBentryALTinterwordspacing
A.~Rashwan, K.~Briggs, C.~Budd, and L.~Kreusser, ``Enforcing convex constraints
  in graph neural networks,'' in \emph{Advances in Neural Information
  Processing Systems}, vol.~38, 2026, pp. 172\,723--172\,750. [Online].
  Available:
  \url{https://proceedings.neurips.cc/paper_files/paper/2025/hash/fc16c02dfd3086dee22f1b999e03ad8b-Abstract-Conference.html}
\BIBentrySTDinterwordspacing

\bibitem{siksnys2018prescriptive}
\BIBentryALTinterwordspacing
L.~Siksnys and T.~B. Pedersen, ``Prescriptive analytics,'' in
  \emph{Encyclopedia of database systems}.\hskip 1em plus 0.5em minus
  0.4em\relax Springer, 2018. [Online]. Available:
  \url{https://doi.org/10.1007/978-1-4614-8265-9_80624}
\BIBentrySTDinterwordspacing

\bibitem{moesmann2025data}
\BIBentryALTinterwordspacing
M.~Moesmann and T.~B. Pedersen, ``Data-driven prescriptive analytics
  applications: A comprehensive survey,'' \emph{Information Systems}, vol. 134,
  p. 102576, 2025. [Online]. Available:
  \url{https://doi.org/10.1016/j.is.2025.102576}
\BIBentrySTDinterwordspacing

\bibitem{elmachtoub2022smart}
\BIBentryALTinterwordspacing
A.~N. Elmachtoub and P.~Grigas, ``Smart “predict, then optimize”,''
  \emph{Management Science}, vol.~68, no.~1, pp. 9--26, 2022. [Online].
  Available: \url{https://doi.org/10.1287/mnsc.2020.3922}
\BIBentrySTDinterwordspacing

\bibitem{caro2019coordination}
\BIBentryALTinterwordspacing
F.~Caro, F.~Babio, and F.~Pe{\~n}a, ``Coordination of inventory distribution
  and price markdowns for clearance sales at zara,'' in \emph{Operations in an
  Omnichannel World}.\hskip 1em plus 0.5em minus 0.4em\relax Springer, 2019,
  pp. 311--339. [Online]. Available:
  \url{https://doi.org/10.1007/978-3-030-20119-7_13}
\BIBentrySTDinterwordspacing

\bibitem{meliou2012tiresias}
\BIBentryALTinterwordspacing
A.~Meliou and D.~Suciu, ``Tiresias: the database oracle for how-to queries,''
  in \emph{Proceedings of the 2012 ACM SIGMOD International Conference on
  Management of Data}, 2012, pp. 337--348. [Online]. Available:
  \url{https://doi.org/10.1145/2213836.2213875}
\BIBentrySTDinterwordspacing

\bibitem{zhou2022database}
X.~Zhou, C.~Chai, G.~Li, and J.~Sun, ``Database meets artificial intelligence:
  A survey,'' \emph{IEEE Transactions on Knowledge and Data Engineering},
  vol.~34, no.~3, pp. 1096--1116, 2022.

\bibitem{yu2020reinforcement}
X.~Yu, G.~Li, C.~Chai, and N.~Tang, ``Reinforcement learning with {Tree-LSTM}
  for join order selection,'' in \emph{Proceedings of the 36th IEEE
  International Conference on Data Engineering (ICDE)}.\hskip 1em plus 0.5em
  minus 0.4em\relax IEEE, 2020, pp. 1297--1308.

\bibitem{marcus2021bao}
R.~Marcus, P.~Negi, H.~Mao, N.~Tatbul, M.~Alizadeh, and T.~Kraska, ``{Bao}:
  Making learned query optimization practical,'' in \emph{Proceedings of the
  2021 International Conference on Management of Data (SIGMOD)}.\hskip 1em plus
  0.5em minus 0.4em\relax ACM, 2021, pp. 1275--1288.

\bibitem{kraska2018case}
T.~Kraska, A.~Beutel, E.~H. Chi, J.~Dean, and N.~Polyzotis, ``The case for
  learned index structures,'' in \emph{Proceedings of the 2018 International
  Conference on Management of Data (SIGMOD)}.\hskip 1em plus 0.5em minus
  0.4em\relax ACM, 2018, pp. 489--504.

\bibitem{ding2020alex}
J.~Ding, U.~F. Minhas, J.~Yu, C.~Wang, J.~Do, Y.~Li, H.~Zhang, B.~Chandramouli,
  J.~Gehrke, D.~Kossmann, D.~Lomet, and T.~Kraska, ``{ALEX}: An updatable
  adaptive learned index,'' in \emph{Proceedings of the 2020 ACM SIGMOD
  International Conference on Management of Data}.\hskip 1em plus 0.5em minus
  0.4em\relax ACM, 2020, pp. 969--984.

\bibitem{mazyavkina2021reinforcement}
\BIBentryALTinterwordspacing
N.~Mazyavkina, S.~Sviridov, S.~Ivanov, and E.~Burnaev, ``Reinforcement learning
  for combinatorial optimization: A survey,'' \emph{Computers \& Operations
  Research}, vol. 134, p. 105400, 2021. [Online]. Available:
  \url{https://doi.org/10.1016/j.cor.2021.105400}
\BIBentrySTDinterwordspacing

\bibitem{he2014learning}
\BIBentryALTinterwordspacing
H.~He, H.~Daum{\'e}, and J.~Eisner, ``Learning to search in branch and bound
  algorithms,'' in \emph{Advances in Neural Information Processing Systems},
  vol.~27, 2014. [Online]. Available:
  \url{http://papers.neurips.cc/paper/5495-learning-to-search-in-branch-and-bound-algorithms}
\BIBentrySTDinterwordspacing

\bibitem{zhang2025learning}
\BIBentryALTinterwordspacing
X.~Zhang, L.~Chen, Z.~Yang, and Z.~Zeng, ``Learning to select cutting planes in
  mixed integer linear programming solving,'' \emph{Expert Systems with
  Applications}, p. 129924, 2025. [Online]. Available:
  \url{https://doi.org/10.1016/j.eswa.2025.129924}
\BIBentrySTDinterwordspacing

\bibitem{baltean2019scoring}
\BIBentryALTinterwordspacing
R.~Baltean-Lugojan, P.~Bonami, R.~Misener, and A.~Tramontani, ``Scoring
  positive semidefinite cutting planes for quadratic optimization via trained
  neural networks,'' \emph{Optimization Online}, 2019. [Online]. Available:
  \url{https://optimization-online.org/?p=17362}
\BIBentrySTDinterwordspacing

\bibitem{kuang2025accelerate}
\BIBentryALTinterwordspacing
Y.~Kuang, X.~Li, J.~Wang, F.~Zhu, M.~Lu, Z.~Wang, J.~Zeng, H.~Li, Y.~Zhang, and
  F.~Wu, ``Accelerate presolve in large-scale linear programming via
  reinforcement learning,'' \emph{IEEE Transactions on Pattern Analysis and
  Machine Intelligence}, 2025. [Online]. Available:
  \url{https://doi.org/10.1109/TPAMI.2025.3562286}
\BIBentrySTDinterwordspacing

\bibitem{li2024machine}
\BIBentryALTinterwordspacing
X.~Li, F.~Zhu, H.-L. Zhen, W.~Luo, M.~Lu, Y.~Huang, Z.~Fan, Z.~Zhou, Y.~Kuang,
  Z.~Wang \emph{et~al.}, ``Machine learning insides optverse ai solver: Design
  principles and applications,'' \emph{arXiv preprint arXiv:2401.05960}, 2024.
  [Online]. Available: \url{https://doi.org/10.48550/arXiv.2401.05960}
\BIBentrySTDinterwordspacing

\bibitem{nazari2018reinforcement}
\BIBentryALTinterwordspacing
M.~Nazari, A.~Oroojlooy, L.~V. Snyder, and M.~Tak{\'a}{\v{c}}, ``Reinforcement
  learning for solving the vehicle routing problem,'' in \emph{Advances in
  Neural Information Processing Systems}, vol.~31, 2018, pp. 9839--9849.
  [Online]. Available:
  \url{https://proceedings.neurips.cc/paper_files/paper/2018/hash/9fb4651c05b2ed70fba5afe0b039a550-Abstract.html}
\BIBentrySTDinterwordspacing

\bibitem{wang2022unsupervised}
\BIBentryALTinterwordspacing
H.~P. Wang, N.~Wu, H.~Yang, C.~Hao, and P.~Li, ``Unsupervised learning for
  combinatorial optimization with principled objective relaxation,'' in
  \emph{Advances in Neural Information Processing Systems}, vol.~35, 2022, pp.
  31\,444--31\,458. [Online]. Available:
  \url{https://proceedings.neurips.cc/paper_files/paper/2022/hash/cbc1ad2066f0afebbcea930c5688fc1f-Abstract-Conference.html}
\BIBentrySTDinterwordspacing

\bibitem{wang2023unsupervised}
\BIBentryALTinterwordspacing
H.~Wang and P.~Li, ``Unsupervised learning for combinatorial optimization needs
  meta-learning,'' \emph{arXiv preprint}, 2023. [Online]. Available:
  \url{https://doi.org/10.48550/arXiv.2301.03116}
\BIBentrySTDinterwordspacing

\bibitem{nandwani2019primal}
\BIBentryALTinterwordspacing
Y.~Nandwani, A.~Pathak, and P.~Singla, ``A primal dual formulation for deep
  learning with constraints,'' in \emph{Advances in Neural Information
  Processing Systems}, vol.~32, 2019. [Online]. Available:
  \url{https://proceedings.neurips.cc/paper_files/paper/2019/hash/cf708fc1decf0337aded484f8f4519ae-Abstract.html}
\BIBentrySTDinterwordspacing

\bibitem{marquezneila2017imposing}
P.~M{\'a}rquez-Neila, M.~Salzmann, and P.~Fua, ``Imposing hard constraints on
  deep networks: Promises and limitations,'' CVPR Workshop on Negative Results
  in Computer Vision, 2017, arXiv:1706.02025.

\bibitem{min2024hardnet}
Y.~Min and N.~Azizan, ``{HardNet}: Hard-constrained neural networks with
  universal approximation guarantees,'' arXiv:2410.10807, 2024.

\bibitem{yin2019understanding}
\BIBentryALTinterwordspacing
P.~Yin, J.~Lyu, S.~Zhang, S.~Osher, Y.~Qi, and J.~Xin, ``Understanding
  straight-through estimator in training activation quantized neural nets,''
  \emph{arXiv preprint}, 2019. [Online]. Available:
  \url{https://doi.org/10.48550/arXiv.1903.05662}
\BIBentrySTDinterwordspacing

\bibitem{lee2019deep}
\BIBentryALTinterwordspacing
H.~Lee, S.~H. Lee, and T.~Q. Quek, ``Deep learning for distributed
  optimization: Applications to wireless resource management,'' \emph{IEEE
  Journal on Selected Areas in Communications}, vol.~37, no.~10, pp.
  2251--2266, 2019. [Online]. Available:
  \url{https://doi.org/10.1109/JSAC.2019.2933890}
\BIBentrySTDinterwordspacing

\bibitem{huang2021augmented}
\BIBentryALTinterwordspacing
J.~Huang, H.~Wang, and T.~Zhou, ``An augmented lagrangian deep learning method
  for variational problems with essential boundary conditions,''
  \emph{Communications in Computational Physics}, vol.~31, no.~3, p. 966–986,
  Mar. 2022. [Online]. Available:
  \url{https://global-sci.com/cicp/article/view/7051}
\BIBentrySTDinterwordspacing

\bibitem{jin2019minmax}
\BIBentryALTinterwordspacing
C.~Jin, P.~Netrapalli, and M.~I. Jordan, ``Minmax optimization: Stable limit
  points of gradient descent ascent are locally optimal,'' \emph{arXiv
  preprint}, 2019. [Online]. Available:
  \url{https://doi.org/10.48550/arXiv.1902.00618}
\BIBentrySTDinterwordspacing

\bibitem{agrawal2019differentiable}
\BIBentryALTinterwordspacing
A.~Agrawal, B.~Amos, S.~Barratt, S.~Boyd, S.~Diamond, and J.~Z. Kolter,
  ``Differentiable convex optimization layers,'' in \emph{Advances in Neural
  Information Processing Systems}, vol.~32, 2019. [Online]. Available:
  \url{https://proceedings.neurips.cc/paper/2019/hash/9ce3c52fc54362e22053399d3181c638-Abstract.html}
\BIBentrySTDinterwordspacing

\bibitem{frerix2020homogeneous}
\BIBentryALTinterwordspacing
T.~Frerix, M.~Nie{\ss}ner, and D.~Cremers, ``Homogeneous linear inequality
  constraints for neural network activations,'' in \emph{Proceedings of the
  IEEE/CVF Conference on Computer Vision and Pattern Recognition Workshops},
  2020, pp. 748--749. [Online]. Available:
  \url{https://doi.org/10.1109/CVPRW50498.2020.00382}
\BIBentrySTDinterwordspacing

\bibitem{wang2023linsatnet}
\BIBentryALTinterwordspacing
R.~Wang, Y.~Zhang, Z.~Guo, T.~Chen, X.~Yang, and J.~Yan, ``{LinSATNet}: the
  positive linear satisfiability neural networks,'' in \emph{International
  Conference on Machine Learning}.\hskip 1em plus 0.5em minus 0.4em\relax PMLR,
  2023, pp. 36\,605--36\,625. [Online]. Available:
  \url{https://proceedings.mlr.press/v202/wang23at/wang23at.pdf}
\BIBentrySTDinterwordspacing

\bibitem{brosowsky2021sample}
\BIBentryALTinterwordspacing
M.~Brosowsky, F.~Keck, O.~D{\"u}nkel, and M.~Z{\"o}llner, ``Sample-specific
  output constraints for neural networks,'' in \emph{Proceedings of the AAAI
  Conference on Artificial Intelligence}, vol.~35, no.~8, 2021, pp. 6812--6821.
  [Online]. Available: \url{https://doi.org/10.1609/aaai.v35i8.16841}
\BIBentrySTDinterwordspacing

\end{thebibliography}

\end{document}